\let\FTaCbibliographystyle\bibliographystyle
\renewcommand{\bibliographystyle}[1]{\FTaCbibliographystyle{ftac}}
\documentclass[pdflatex,sn-mathphys-ay]{sn-jnl}
\let\bibliographystyle\FTaCbibliographystyle
\usepackage{graphicx}%
\usepackage{stackengine}
\usepackage{overpic}
\newcommand{\panellabel}[1]{{\small(#1)}}%
\newcommand{\panel}[3][0.49\textwidth]{\stackinset{l}{1pt}{t}{1pt}{\panellabel{#2}}{\includegraphics[width=#1]{#3}}}%
\usepackage{multirow}%
\usepackage{amsmath,amssymb,amsfonts}%
\usepackage{amsthm}%
\usepackage{mathrsfs}%
\usepackage[title]{appendix}%
\usepackage{xcolor}%
\definecolor{emerald}{cmyk}{1,0,0.5,0}%
\usepackage{textcomp}%
\usepackage{manyfoot}%
\usepackage{booktabs}%
\usepackage{algorithm}%
\usepackage{algorithmicx}%
\usepackage{algpseudocode}%
\usepackage{listings}%
\usepackage{comment}%

\theoremstyle{thmstyleone}%
\theoremstyle{thmstyletwo}%

\theoremstyle{thmstylethree}%

\hypersetup{hypertexnames=false}
\begin{document}

\title[Transport of small inertial particles]{Transport of small inertial particles in temporally developing stratified turbulent boundary layers}

\author*[1,2]{\fnm{Baptiste} \sur{Hardy}}\email{baptiste.hardy@uclouvain.be}

\author[2]{\fnm{Andrea} \sur{Ramogida}}

\author[2]{\fnm{Mammad} \sur{Norouzi}}

\author[2]{\fnm{Pedro} \sur{Costa}}

\affil*[1]{\orgdiv{Institute of Mechanics, Materials and Civil Engineering}, \orgname{Université catholique de Louvain}, \orgaddress{\street{Place du Levant, 2}, \city{Louvain-la-Neuve}, \postcode{1348}, \country{Belgium}}}

\affil[2]{\orgdiv{Process \& Energy Department}, \orgname{Delft University of Technology}, \orgaddress{\street{Leeghwaterstraat, 39}, \city{Delft}, \postcode{2628 CB}, \country{The Netherlands}}}

\abstract{Using direct numerical simulation, we study the transport of small inertial point particles in temporally developing turbulent boundary layers, under neutral and stable stratification conditions.
Near the wall, the particles accumulate through turbophoresis and sample low-speed streaks, with similar dynamics in wall units in the two flows. In this region, stratification acts by lowering the friction velocity and by reducing the supply of particles from the more depleted outer layer.
Conversely, at the boundary-layer edge, the stably stratified flow develops a concentration peak just beneath the turbulent/non-turbulent interface that keeps growing with time, up to four times the initial concentration, whereas the neutral flow forms only a weak peak that decays after an early maximum. As the upward particle drift towards the boundary-layer edge is similar in the two flows, this peak results from the slower growth of the stable boundary layer. The more inertial particles nearly keep pace with this slow growth, and the weak entrainment at the interface returns only a few of them into the layer. Finally, when gravity is included, settling speeds comparable to the upward drift quickly suppress the edge accumulation.}


\maketitle

\section{Introduction}\label{sec1}

Sand and dust storms, the dispersion of pollutants in the atmosphere, and the fallout of volcanic ash are a few examples in which the interaction between solid particles and a turbulent wall-bounded flow plays a crucial role. Small inertial particles carried by a turbulent boundary layer experience fluid motions spanning a wide range of time scales, from rapid near-wall fluctuations to the slower motions in the outer flow. Their finite response time allows them to preferentially sample some of these motions, producing heterogeneous distributions that differ from those of fluid tracers. Atmospheric observations of snow, for example, reveal spatial clustering and a relation between local particle concentration and settling velocity~\citep{li2021}. In the atmospheric boundary layer, particles are moreover frequently transported under stable stratification, for instance at night, when the cooled ground weakens the vertical turbulent mixing and slows the growth of the boundary layer. Predicting how particle distributions develop therefore requires an understanding of particle inertia together with the spatial inhomogeneity, evolution and stratification of the carrier turbulence.

Much of the understanding of particle transport near walls comes from studies of fully developed flows. The inhomogeneity of turbulent fluctuations produces a mean wall-normal drift for inertial particles, commonly termed turbophoresis, which contributes to accumulation near the wall~\citep{reeks1983}.
Particle transport is also closely connected to coherent sweep and ejection events and to the preferential sampling of near-wall motions, with inertial particles concentrating in low-speed, low-vorticity regions near the wall~\citep{rouson2001,Marchioli2002}. \citet{johnson2020} showed that turbophoresis is opposed, at low and moderate friction Stokes numbers, by the biased sampling of ejections, which pushes the particles away from the wall, whereas at higher Stokes numbers this bias is negligible and the near-wall concentration is inversely proportional to the wall-normal particle velocity variance. The friction Stokes number, based on the viscous time scale, thus provides a useful measure of the particle response in the near-wall region. Extending this picture to a developing boundary layer requires accounting for changes in both the near-wall turbulence and the outer flow.

In a spatially developing boundary layer, the viscous and outer time scales grow at different rates downstream, so that the Stokes numbers of a given population based on these two scales also evolve at different rates. \citet{sardina2012} showed that the dynamics of the two regions follow different Stokes numbers: the near-wall accumulation depends mainly on the viscous Stokes number, with a memory of the upstream history, whereas the outer distribution is organized by a Stokes number based on the displacement thickness. At matched outer Stokes number, outer concentration profiles from different particle populations and streamwise locations collapsed when the wall distance and the particle concentration were scaled by the displacement thickness and the concentration minimum, respectively. Their simulations also exhibited a concentration minimum at approximately one displacement thickness from the wall and, for the most inertial reported population, a second maximum near the boundary-layer edge. Further analysis of the same simulation campaign demonstrated that particles originating in the free stream approach the wall differently from those injected within the turbulent region~\citep{sardina2014}. Particle supply and transport history therefore enter the description alongside the local response parameters.

Experiments in external boundary layers provide complementary insight into particle motion and organization. In wind-tunnel boundary layers at friction Reynolds numbers up to about $2\times10^4$, \citet{berk2020} found that inertial particles lag the fluid by a mean slip of the order of the friction velocity. Closer to the wall, the particles lag the fluid at their own position while, farther from it, the local slip becomes small and the lag mainly reflects their preferential sampling of low-speed, ejecting fluid. In wall-parallel planes, the particle streaks were also found to largely overlap the large-scale low-speed regions, with their width increasing linearly with the friction Stokes number~\citep{berk2023}. Field measurements in the atmospheric surface layer show that sand also concentrates in low-speed structures and, already at small mass loadings, slows the convection of the turbulent structures~\citep{li2026convection}. These observations connect particle distributions to motions extending beyond the immediate vicinity of the wall. In the outer layer, simulations of spatially developing layers with two-way coupling report particle accumulation beneath the turbulent/non-turbulent interface, together with changes in its geometry~\citep{wei2024}. Following the development of concentration and velocity statistics across the layer can thus help connect near-wall distribution with particle transport in the outer region.

As mentioned above, stable stratification is also expected to modify particle transport, by damping vertical turbulent motions and slowing the growth of the boundary layer. In homogeneous stably stratified turbulence, \citet{vanaartrijk2008} found that stronger stratification reduced small-scale preferential concentration and made particle clustering anisotropic, and their subsequent study showed that inertia changes the vertical dispersion of particles with respect to fluid tracers, whose vertical displacements are limited by the stratification~\citep{vanaartrijk2009}. These results concern local clustering and dispersion, which need not change in the same way as a mean wall-normal concentration profile. Particle transport in thermally stratified channels has also been studied in the context of deposition and thermophoresis~\citep{dong2011}, but channel flows have no growing turbulent region and no interface with a quiescent fluid through which particles are taken into the flow. Particle-laden boundary layers have been simulated under unstable stratification, with a focus on the modulation of turbulence by the particles~\citep{li2019unstable}, whereas particle transport in stably stratified boundary layers has received little attention. The open question is then how stable stratification redistributes particles between the near-wall region, the outer layer and the boundary-layer edge.

The temporally developing boundary layer offers a convenient framework to follow a population of particles as the turbulent region grows, adjacent to a free stream. In this configuration, a moving wall drives a layer that develops into an initially quiescent fluid. \citet{KozulEtAl2016TTBL} demonstrated correspondence between temporal and spatial carrier-flow statistics once the influence of initial conditions diminishes, supported by an analysis of their high-Reynolds-number similarity. The extension to a cooled wall with buoyancy provides a corresponding framework for stable stratification~\citep{HardyCosta2026}. Releasing particles at a prescribed stage of carrier-flow development gives all populations the same release time, while their inner and outer response measures continue to evolve. However, whether particle statistics in temporally and spatially developing layers also correspond, given that particles are released at once in the former and injected continuously in the latter, remains to be shown.

Gravitational settling also adds a transport velocity of its own and changes the fluid motions sampled by inertial particles~\citep{bragg2021}, and its effect on the concentration also depends on how particles enter, leave or remain in the flow~\citep{zhang2026}.

Here, we use direct numerical simulations to investigate the transport of small heavy particles in neutral and stably stratified temporally developing turbulent boundary layers. We examine how the wall-normal concentration profiles develop and assess their organization in terms of inner and outer particle response scales. We then characterize the near-wall concentration and velocity statistics, and identify how and why stable stratification modifies the depletion of the outer layer and the accumulation at the boundary-layer edge. We show that the stronger edge accumulation of the stable case does not result from a stronger upward drift of the particles, but from the slower growth of the stratified layer, which the more inertial particles nearly keep pace with. Finally, we vary the settling acceleration at fixed particle size and assess the influence of the shear-induced lift force. Varying the acceleration at fixed size separates the effect of settling from that of particle inertia.

This paper is organized as follows. Section~\ref{sec2} describes the flow configuration, the governing equations of both phases, and the numerical set-up. Section~\ref{sec3} first compares the two carrier flows (Section~\ref{sec:carrier}), then examines the evolution of the particle distribution across the boundary layer (Section~\ref{sec:profiles}) and the near-wall particle dynamics (Section~\ref{sec:near-wall}). The accumulation at the boundary-layer edge is described in Section~\ref{sec:edge}, and the mechanism of its enhancement under stable stratification is analysed in Section~\ref{sec:mechanism}. Section~\ref{sec:settling} assesses the effects of settling and lift. Finally, Section~\ref{sec4} summarizes the main conclusions and opens perspectives.

\section{Governing equations and computational set-up}\label{sec2}

\subsection{Flow configuration and governing equations}\label{sec:fluid}
We perform direct numerical simulations (DNS) of inertial-particle transport in neutral and stably stratified temporally developing turbulent boundary layers (TTBLs). The carrier flow configuration follows \citet{HardyCosta2026}, based on the neutral set-up proposed in \citet{KozulEtAl2016TTBL}. A horizontal wall moves at a constant velocity $U_w\mathbf e_x$ beneath an initially quiescent far field. We denote the coordinates $x$, $y$ and $z$ as the streamwise, spanwise and wall-normal directions, respectively.

We consider the Navier--Stokes equations for a stably-stratified fluid under the Oberbeck--Boussinesq approximation. Accordingly, the fluid velocity $\mathbf U=(U,V,W)$, kinematic pressure $P$ and temperature difference with respect to the far field $\Theta=T-T_\infty$ satisfy
\begin{align}
    \nabla\cdot\mathbf U &= 0, \label{eq:NS1}\\
    \partial_t\mathbf U+(\mathbf U\cdot\nabla)\mathbf U
    &= -\nabla P+\nu\nabla^2\mathbf U-\beta\Theta\mathbf g, \label{eq:NS2}\\
    \partial_t\Theta+(\mathbf U\cdot\nabla)\Theta
    &= \alpha\nabla^2\Theta, \label{eq:NS3}
\end{align}
where $\nu$ and $\alpha$ are the kinematic viscosity and thermal diffusivity, $\beta$ is the thermal expansion coefficient, and $\mathbf g=-g\mathbf e_z$ is the gravitational acceleration. Surface cooling imposes a wall-to-free-stream temperature difference $\Theta_w=-\Delta T$, with $\Delta T=T_\infty-T_w>0$, thereby producing stable stratification. The neutral reference case is obtained by setting $g=0$.
The computational domain is periodic along $x$ and $y$. Along $z$, we impose no-slip/no-penetration and constant temperature boundary conditions at the moving, cold bottom surface ($z=0$): $\{U,V,W,\Theta\}=\{U_w,0,0,-\Delta T\}$, and free-slip, adiabatic conditions at the top boundary ($z=L_z$):  $\{\partial_z U=\partial_z V=0$, $W=0$ and $\partial_z\Theta=0\}$ \citep{KozulEtAl2016TTBL,HardyCosta2026}.

We adopt the cases described in \citet{HardyCosta2026}, with a nominal Reynolds number $Re_0=U_wd_0/\nu=1000$, where $d_0$ is the trip width in the initial condition \citep{KozulEtAl2016TTBL} as described in Section \ref{sec:setup}. The Prandtl number is set to $Pr=\nu/\alpha=0.71$. Finally, stratification is characterized by a nominal Richardson number $Ri_0=\beta g\Delta T d_0/U_w^2$ of 0.004 in the stable case and 0 in the neutral reference. As shown in \citet{HardyCosta2026}, these governing parameters resulted in a carrier flow with significant modulation of turbulence due to stratification effects, which was sustained over a long time window.

To facilitate comparison with conventional boundary-layer data, velocity is reported as $\{u,v,w\}=\{U_w-U,V,W\}$, with overbars over these variables denoting horizontal ($x$--$y$) averaging. As conventional in analysing wall turbulence, we define the friction velocity as $u_\tau=(\nu|\partial_z\overline u|_{z=0})^{1/2}$, from which a viscous wall unit $\nu/u_\tau$ may be used for inner scaling (denoted by a superscript ${}^+$). By default, we describe the temporal flow development as measured by the momentum-thickness Reynolds number $Re_\theta=U_w\theta/\nu$, where $\theta=\int_0^{L_z}(\overline u/U_w)(1-\overline u/U_w)\,\mathrm dz$, as it provides a convenient reference for comparison with spatially developing turbulent boundary layer data. Finally, the displacement thickness is defined as $\delta^*=\int_0^{L_z}(1-\overline u/U_w)\,\mathrm dz$, and the boundary-layer thickness $\delta$ is the height at which $\overline u=0.99U_w$ (or $\overline U=0.01U_w$).

\subsection{Lagrangian point-particle method}\label{sec:particles}
We track dense spherical particles of diameter $d_p$ using a one-way-coupled point-particle formulation. Their position $\mathbf X_p$ and velocity $\mathbf U_p$ are evolved according to
\begin{align}
    \dot{\mathbf X}_p & = \mathbf U_p, \\
    \dot{\mathbf U}_p & =\frac{\mathbf U_{f@p}-\mathbf U_p}{\tau_p}
      \left(1+0.15Re_p^{0.687}\right)
      +\mathbf g_p, \label{eq:particle-velocity}
\end{align}
where $\mathbf U_{f@p}$ is the fluid velocity sampled at the particle position, and $\tau_p=\rho_p d_p^2/(18\mu)$ is the Stokes response time (with $\rho_p$ being the particle density and $\mu = \rho_f \nu$ the fluid dynamic viscosity). The particle Reynolds number $Re_p=d_p|\mathbf U_{f@p}-\mathbf U_p|/\nu$ is based on the instantaneous slip velocity, which is used in the nonlinear drag correction following \citet{SchillerNaumann1933}. The prescribed gravitational acceleration $\mathbf g_p=-g_p\mathbf e_z$ is zero for the baseline populations, and constant and pointing downward for the settling populations, with $g_pd_0/U_w^2=4\times10^{-6}$, $4\times10^{-5}$ or $4\times10^{-4}$ (Table~\ref{tab:particles}). Retaining only the drag force and gravity in the force model is justified by the large density ratio between the particles and the carrier fluid \citep{armenio2001}, although the shear-induced lift can become comparable to the drag near the wall for the largest particles \citep{costa2020,gao2024}. To assess the possible influence of lift, two settling populations are repeated with an additional shear-induced lift force, following \citet{Saffman1965} with the finite-Reynolds-number correction of \citet{Mei1992}.
For these populations, the lift acceleration
\begin{equation}
    \mathbf a_L=\frac{6.46}{12\pi}\,\frac{f_L\,Re_\omega^{1/2}}{\tau_p}\,
    (\mathbf U_{f@p}-\mathbf U_p)\times\frac{\boldsymbol\omega_{f@p}}{|\boldsymbol\omega_{f@p}|}
    \label{eq:lift}
\end{equation}
is added to the right-hand side of Eq.~\eqref{eq:particle-velocity}, where $\boldsymbol\omega_{f@p}$ is the fluid vorticity sampled at the particle position and $Re_\omega=d_p^2|\boldsymbol\omega_{f@p}|/\nu$ is the shear Reynolds number. With $f_L=1$, Eq.~\eqref{eq:lift} is the lift force of \citet{Saffman1965}, $1.615\,\mu d_p^2|\mathbf U_{f@p}-\mathbf U_p|\,(|\boldsymbol\omega_{f@p}|/\nu)^{1/2}$, in vector form and divided by the particle mass. The correction of \citet{Mei1992} is $f_L=(1-0.3314\chi^{1/2})\,e^{-Re_p/10}+0.3314\chi^{1/2}$ for $Re_p\le40$, and $f_L=0.0524\,(\chi Re_p)^{1/2}$ otherwise, with $\chi=Re_\omega/(2Re_p)$.

Particle inertia is characterized by the nominal Stokes number $St_0=\tau_pU_w/d_0$. We also define the friction (or inner) Stokes number $St^+=\tau_pu_\tau^2/\nu$ and the outer Stokes number $St_{\delta^*}=\tau_pU_w/\delta^*$ to compare the response time with the viscous and outer-flow time scales. The outer Stokes number is based on $\delta^*$ rather than $\theta$ because, in a temporally developing layer, the plane-averaged streamwise momentum equation gives exactly $\mathrm d\delta^*/\mathrm dX=u_\tau^2/U_w^2 = C_f/2$. The displacement thickness thus quantifies the momentum transferred from the wall, as the momentum thickness does in a spatially developing layer through the von K\'arm\'an momentum integral. This choice also follows the outer scaling of \citet{sardina2012}. Settling is characterized by the particle Froude number $Fr_p=u_\tau/(\tau_pg_p)$, the ratio of friction velocity to the Stokes settling-speed scale. The baseline populations have $Fr_p=\infty$. Although $\tau_p$ and $g_p$ are fixed for each population, $St^+$, $St_{\delta^*}$ and finite values of $Fr_p$ evolve with the carrier flow.

\subsection{Numerical method and simulation parameters}\label{sec:setup}
Governing equations \eqref{eq:NS1}--\eqref{eq:NS3} are solved with the GPU-accelerated CaNS finite-difference solver~\citep{Costa2018CaNS,CostaEtAl2021GPU}, coupled to the Lagrangian particle tracking strategy detailed in Section~\ref{sec:particles}. Spatial derivatives use second-order centred finite differences on a staggered Cartesian grid. A fractional-step method enforces incompressibility through a pressure-correction Poisson solver, using horizontal fast Fourier transforms and a direct tridiagonal solver along the wall-normal direction. Homogeneous Neumann conditions are applied to the pressure correction at both horizontal boundaries. The fluid uses a three-stage, low-storage Runge--Kutta scheme with adaptive time step. The wall-normal momentum and scalar diffusion terms are integrated with the Crank--Nicolson scheme. Particles are advanced at each fluid substep of the Runge--Kutta scheme: their velocity is updated with a forward Euler scheme while position is updated by Crank--Nicolson, using the newly updated and the previous velocity values.
At the lower wall and upper boundary, an elastic reflection reverses the wall-normal velocity, keeping particle centres in $r_p\leq z\leq L_z-r_p$, where $r_p=d_p/2$. The interpolated fluid velocity $\mathbf U_{f@p}$ is obtained by trilinear interpolation of each component on its native staggered grid.

Table~\ref{tab:carrier} summarizes the two carrier-flow simulations, with their stratification, domains, grids, and particle release times, and the ranges of $Re_\tau$ and $Ri_\tau$ that they cover after release. The mesh is uniform horizontally and clustered towards the lower wall. The positions $z_{f,k}$ of the cell faces along $z$, $k=0,\ldots,N_z$, follow the mapping below, with stretching parameter $\gamma=2$:
\[
    z_{f,k}=L_z\left[1+\frac{\tanh\!\left(\gamma[k/N_z-1]\right)}{\tanh\gamma}\right],
\]
and cell centres lie midway between neighbouring faces. The neutral case is analysed until the boundary layer reaches about a third of the domain height ($Re_\theta\approx8300$), to limit the influence of the upper boundary. In the stable case, stratification caps the growth of the boundary layer, which reaches only $\delta/L_z\approx0.2$ by the last frame ($Re_\theta\approx4400$).

\begin{table}[t]
    \caption{Carrier-flow configurations and particle release conditions. Domain lengths are scaled by $d_0$, and $t_r$ is the particle release time measured from fluid initialization. Both cases have $Re_0=1000$ and $Pr=0.71$, with the particles being released at $Re_{\theta}\approx 885$. The friction Reynolds number $Re_\tau=u_\tau\delta/\nu$ and the friction Richardson number $Ri_\tau=\beta g\Delta T\delta/u_\tau^2$ are given from release to the last frame analysed (Section~\ref{sec:setup}).}%
    \label{tab:carrier}
    \centering
    \begin{tabular}{@{}lcccccc@{}}
        \toprule
        Case & $Ri_0$ & $(L_x,L_y,L_z)/d_0$ & $(N_x,N_y,N_z)$ & $t_rU_w/d_0$ & $Re_\tau$ & $Ri_\tau$\\
        \midrule
        Neutral & 0 & $(300,150,240)$ & $(1536,1536,1536)$ & 148.49 & 340--2620 & 0\\
        Stable & 0.004 & $(300,150,120)$ & $(1536,1536,768)$~ & 166.76 & 315--583~~ & 13--201\\
        \bottomrule
    \end{tabular}
\end{table}

The flow is initialized with a streamwise shear layer centred at $z=d_0$, following the trip initialization of \citet{KozulEtAl2016TTBL}. The mean velocity $\overline u$ is set to $U_w[1-F(z;\ell_\nu)]$, where $F(z;\ell)=[1+\tanh((d_0-z)/(2\ell))]/2$ and $\ell_\nu=54\nu/U_w$. The mean temperature difference to the far field $\bar \Theta$ is similarly initialized to $-\Delta T F(z;\ell_\alpha)$ in both cases, with $\ell_\alpha=54\alpha/U_w$. Uniform random perturbations bounded by $0.05U_w$ are added to each velocity component, and perturbations bounded by $0.05\Delta T$ are added to the temperature field.

Particles are released after sufficient carrier-flow development, when $Re_\theta$ reaches approximately 885 (Table~\ref{tab:carrier}); time is measured from release as $t-t_r$. For each population, the initial positions are drawn at random from a uniform distribution over the whole domain, with centres in $r_p\leq z\leq L_z-r_p$, and the initial velocities are set equal to $\mathbf U_{f@p}$ at release. A uniform start avoids concentration gradients in the initial condition, which would drive a turbulent diffusive flux of their own and be hard to separate from the effect of the flow on the particles. Any later departure from uniformity therefore results from the particle dynamics in the developing flow alone. Since the boundary layer fills only about $3\,\%$ (neutral) and $6\,\%$ (stable) of the domain height at release, most particles start in the quiescent fluid above it, and the growth of the layer and the entrainment at its edge determine whether and when they reach the turbulent region.

Table~\ref{tab:particles} lists the 18 particle populations, each of $N_p=1.6\times10^6$ particles, which are tracked together in a single simulation of each carrier flow, since one-way coupling leaves the carrier flow unaffected by the particles. They comprise six size classes, $St_0=2$--$200$, each simulated without gravity (baseline) and with the strongest settling acceleration. Two weaker accelerations are added for $St_0=50$ and $100$, and for these two sizes the strongest acceleration is also simulated with the lift force described in Section~\ref{sec:particles}. The strongest acceleration was chosen so that the settling populations of the three largest sizes ($St_0=50$--$200$) span $Fr_p\approx0.3$--$2.4$ over both simulations, covering the range $Fr_p=0.38$--$1.92$ reported by \citet{liu2023} from field measurements of aeolian sandstorms in the near-neutral atmospheric surface layer. Populations of the same size with different gravitational accelerations or force models share the same initial positions and velocities, allowing systematic comparisons of settling and lift effects.

In natural flows, stratification, particle inertia, settling, and lift act together, and their combined effects on the particle concentration are difficult to disentangle. To discern them, we first consider the simplest case, the baseline populations without settling and lift, which respond to the carrier flow alone. Their comparison between the two cases isolates the effect of stratification on particle transport. We then add settling and lift, to show how a mean settling velocity and the shear-induced lift modify this picture.

In the physical system, the particle weight and the buoyancy of the fluid stem from the same gravitational acceleration. Here, the particle gravity $g_p$ is prescribed independently of the buoyancy acceleration $\beta g\Delta T$ that drives the stratified flow, to match the dimensionless groups of the problem at a Reynolds number accessible to direct numerical simulation. The Reynolds number needs only to be high enough to separate the viscous and outer scales of the boundary layer, which $Re_\tau\approx300$--$2600$ provides (Table~\ref{tab:carrier}). The stratification is then set by $Ri_\tau=\beta g\Delta T\,\delta/u_\tau^2$, and the settling by the gravity in wall units, $g^+=g_p\nu/u_\tau^3$, which fixes the product $St^+Fr_p=1/g^+$ for any particle. Matching both to values relevant to atmospheric flows requires $\beta g\Delta T/g_p=Ri_\tau/(g^+Re_\tau)$. In the atmosphere, where the Reynolds number is several orders of magnitude larger, this ratio equals the small relative density difference $\beta\Delta T$. At the present Reynolds numbers, the same ratio must be of order ten, which a single gravitational acceleration cannot provide within the Boussinesq approximation. We therefore set the buoyancy through $Ri_0$ and the particle gravity separately, so that $g^+\approx0.004$--$0.03$, comparable to atmospheric values, while $Ri_\tau$ grows to about 200 (Table~\ref{tab:carrier}). Finally, the density ratio $\rho_p/\rho_f=2100$, close to that of sand in air, is large enough for the force model of Section~\ref{sec:particles} to hold, so that particle inertia is varied through the diameter alone.

\begin{table}[t]
    \caption{Particle population inputs and the ranges of $St^+$ and $Fr_p$ covered in each carrier flow. Each combination of diameter, gravitational acceleration and force model defines a separate population.
The settling accelerations are chosen to span a wide range of particle Froude numbers. The two right-hand columns give $Fr_p$ for the largest acceleration of each size, and the two weaker accelerations of $St_0=50$ and $100$ give values 10 and 100 times larger. Ranges are taken from release to the last frame analysed (Section~\ref{sec:setup}).}
    \label{tab:particles}
    \centering
    \small
    \begin{tabular}{@{}cccccccc@{}}
        \toprule
        \multirow{2}{*}[-0.5ex]{Size class} & \multirow{2}{*}[-0.5ex]{$d_p/d_0$} & \multirow{2}{*}[-0.5ex]{$St_0$} & \multirow{2}{*}[-0.5ex]{$g_p\,d_0/U_w^2\;(\times10^4)$} & \multicolumn{2}{c}{$St^+$} & \multicolumn{2}{c}{$Fr_p$}\\
        \cmidrule(lr){5-6}\cmidrule(l){7-8}
        & & & & Neutral & Stable & Neutral & Stable\\
        \midrule
        1 & 0.00414 & 2   & $0,\ 4$ & 2.6--4.6 & 1.0--4.1 & 45--60 & 28--57\\
        2 & 0.00655 & 5   & $0,\ 4$ & 6.6--12 & 2.5--10 & 18--24 & 11--23\\
        3 & 0.00926 & 10  & $0,\ 4$ & 13--23 & 5.1--21 & 9.1--12 & 5.6--11\\
        4 & 0.02070 & 50  & $0,\ 0.04,\ 0.4,\ 4$ & 66--115 & 25--104 & 1.8--2.4 & 1.1--2.3\\
        5 & 0.02928 & 100 & $0,\ 0.04,\ 0.4,\ 4$ & 131--231 & 51--207 & 0.91--1.2 & 0.56--1.1\\
        6 & 0.04140 & 200 & $0,\ 4$ & 262--462 & 101--414 & 0.45--0.60 & 0.28--0.57\\
        \bottomrule
    \end{tabular}
\end{table}

The statistics discussed in Section~\ref{sec3} are obtained by post-processing the frames saved during the simulations. Fluid statistics are horizontally averaged at each saved time. Particle statistics are evaluated separately for each population in wall-normal slabs. For a slab $k$ containing $N_{p,k}$ particles, the particle number concentration is
\begin{equation}
    c(z_k,t)=\frac{N_{p,k}(t)}{V_{a,k}},
    \label{eq:concentration}
\end{equation}
where $V_{a,k}$ is the part of the slab accessible to particle centres, $r_p\leq z\leq L_z-r_p$. Concentrations are normalized by the mean concentration $c_0=N_p/V_a$, where $V_a=L_xL_y(L_z-d_p)$ is the particle-accessible domain volume and a uniform suspension has $c/c_0=1$.
Particle statistics (concentration profiles, velocity and vorticity moments, and quantities derived therefrom) are obtained by pooling all frames within $\pm2\,\%$ of the target $Re_\theta$. Because the mean flow statistics vary only marginally over this range, this procedure reduces sampling noise. Quantities averaged over the resulting ensemble are denoted by angle brackets, $\langle \cdot \rangle$. Concentrations are computed from the pooled particle counts, whereas velocity and vorticity moments are evaluated as count-weighted averages over the pooled frames. The reported $Re_\theta$ is then the mean value over all accumulated frames. Neutral and stably stratified cases are compared at matched $Re_\theta$, a standard measure of boundary-layer development that has also been used to relate temporally and spatially developing boundary layers~\citep{KozulEtAl2016TTBL}.

\section{Results and discussion}\label{sec3}

\begin{figure}[tp]
    \centering
    \includegraphics[width=\textwidth]{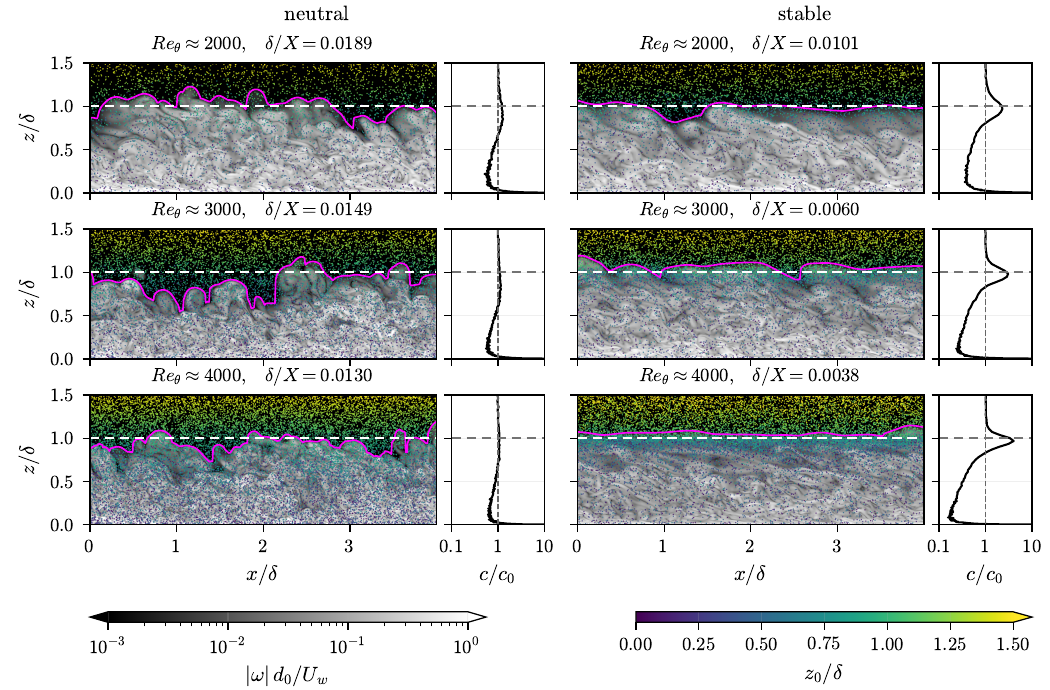}
    \caption{Instantaneous $xz$ slices of the vorticity magnitude $|\omega|\,d_0/U_w$ (grey, logarithmic) overlaid with the particles corresponding to $St_0=50$ (dots, coloured by their release height $z_0/\delta$, scaled with the frame's value of $\delta$; a sample of $2\times10^5$ particles projected over the whole span is shown), in the neutral (left) and stable (right) cases at $Re_\theta\approx2000$, $3000$ and $4000$ (top to bottom). The dashed line indicates the edge $z=\delta$, while the magenta line tracks the turbulent/non-turbulent interface with an enstrophy threshold $\tfrac12|\omega|^2d_0^2/U_w^2=10^{-6}$. Right of each slice: concentration profile $c/c_0$ of the same population in the same frame.}
    \label{fig:slices}
\end{figure}

We begin with a qualitative overview of the two flows and of how they redistribute the particles. Figure~\ref{fig:slices} shows instantaneous slices of both flows at $Re_\theta\approx2000$, $3000$, and $4000$, with the particles of size class $St_0=50$ and spatial dimensions scaled by the boundary-layer thickness $\delta$ of each frame. In the neutral case, the turbulent region is bounded by a sharp and strongly corrugated interface, typical of neutral boundary layer flows \citep{zhang2023tnti}. Conversely, in the stable case, the interface stays nearly flat at $z\approx\delta$, as stratification limits the vertical size of the largest eddies. The stable layer also thickens more slowly, as the ratio $\delta/X$ of its thickness to the distance travelled by the wall, $X=U_wt$, shows: it falls from $0.010$ to $0.004$ between $Re_\theta\approx2000$ and $4000$, against $0.019$ to $0.013$ in the neutral case.

Regarding the particles, Fig.~\ref{fig:slices} colours them by their release height to illustrate how each flow distributes them. Since the release height is scaled by $\delta$ like the vertical axis, a particle that has remained at the same height has the colour of the corresponding vertical position. As quantified by the concentration profiles, we observe accumulation at the wall, as expected from turbophoresis~\citep{reeks1983}, and a depleted region in the lower part of the outer layer. Yet, in the stable case, they also show a sharp peak just beneath the interface that grows with $Re_\theta$, as if the particles carried up were held beneath the interface. The depletion in the outer layer is also much more severe. In the neutral case, the particles near the edge were released close to their present height, and particles from the suspension above keep entering the turbulent region as the layer grows into it. In the stable case, the particles near the edge carry lower release heights than their present position, so they have been carried up to the interface from inside the layer and gather beneath it. In what follows, Section~\ref{sec:carrier} will further describe the carrier flow dynamics, followed by Sections~\ref{sec:profiles}--\ref{sec:mechanism}, which will analyse the mechanisms leading to these non-trivial particle distributions, and Section~\ref{sec:settling} will add settling and lift.

\subsection{Turbulent boundary layers under neutral and stable conditions}\label{sec:carrier}

\begin{figure}[tp]
    \centering

    \panel{a}{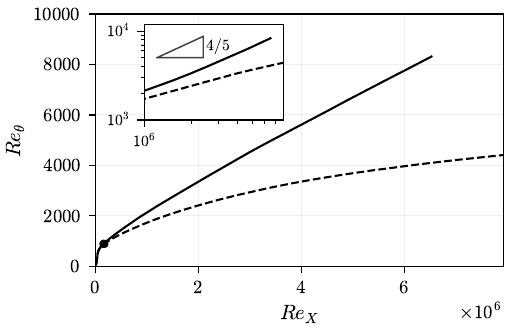}\hfill\panel{b}{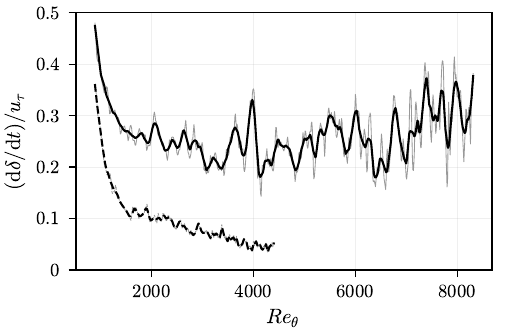}
    \caption{Carrier flow in the neutral (solid) and stable (dashed) cases: (a) $Re_\theta$ against $Re_X=U_w^2t/\nu$ from the start of the simulations, with particle release marked by a dot. The inset shows the same curves for $Re_X\geq10^6$ in logarithmic axes, highlighting the expected $4/5$ slope of the neutral case. (b) Edge speed $(\mathrm d\delta/\mathrm dt)/u_\tau$ against $Re_\theta$ (running mean over 11 consecutive carrier samples in black; unsmoothed values in grey).}
    \label{fig:carrier}
\end{figure}

The carrier single-phase flows studied here (recall Table~\ref{tab:carrier}) have been described in detail in \citet{HardyCosta2026}. Here we summarize only the flow characteristics important to understand the particle dynamics, related to the boundary layer growth, the evolution of near-wall friction and corresponding inner flow scales, and the buoyancy-dominated boundary layer edge. Following \citet{KozulEtAl2016TTBL}, we describe development by $Re_X=U_w^2t/\nu$, the Reynolds number based on the distance $X=U_wt$, which is the temporal counterpart of the streamwise Reynolds number of a spatially developing layer. In the neutral case, Fig.~\ref{fig:carrier}a  shows that $Re_\theta$ grows almost linearly with $Re_X$ after some transient period, close to the power law $Re_\theta\propto Re_X^{4/5}$ of a canonical turbulent boundary layer, consistent with the skin-friction law $C_f\propto Re_\theta^{-1/4}$~\citep[][see inset of Fig.~\ref{fig:carrier}a]{schlichtinghermann2016,cimarelli2024-1}. In the stable case, $Re_\theta$ grows more slowly, for two reasons. First, the displacement thickness grows at a rate set by the wall friction, $\mathrm d\delta^*/\mathrm dX=u_\tau^2/U_w^2$ \citep{KozulEtAl2016TTBL}, and it is now well established that stable stratification reduces $u_\tau$ in turbulent wall-bounded flows~\citep{garcia-villalba2011,zonta2018,HardyCosta2026}. Second, stratification increases the shape factor $H=\delta^*/\theta$, from $1.58$ to $1.79$ between $Re_\theta\approx2000$ and $4000$, against $1.40$ and $1.38$ in the neutral case, so that a given $\delta^*$ corresponds to a smaller $Re_\theta=Re_{\delta^*}/H$. At a prescribed $Re_\theta$, much more time has therefore elapsed since release in the stable case than in the neutral case, which must be kept in mind when comparing particle statistics.

The slower growth of the TBL in the stable case can also be characterized by the edge speed $\mathrm d\delta/\mathrm dt$ (Fig.~\ref{fig:carrier}b). In the neutral case, after an initial decrease, the edge speed fluctuates between about $0.2$ and $0.35\,u_\tau$ without a clear trend. In the stable case, it decreases over the whole range, to about $0.1\,u_\tau$ at $Re_\theta\approx2000$ and $0.05\,u_\tau$ at $4000$. In addition, stable stratification limits the vertical size of the largest eddies to a length set by the Obukhov length $L$~\citep{HardyCosta2026}. In a neutral layer, these eddies grow with the height of the boundary layer and set the large-scale corrugation of the interface through which the quiescent fluid above is entrained. In the stable layer, their size is capped, so less fluid is entrained and the edge advances more slowly, even when its speed is scaled with the lower $u_\tau$.

\begin{figure}[tp]
    \centering

    \panel{a}{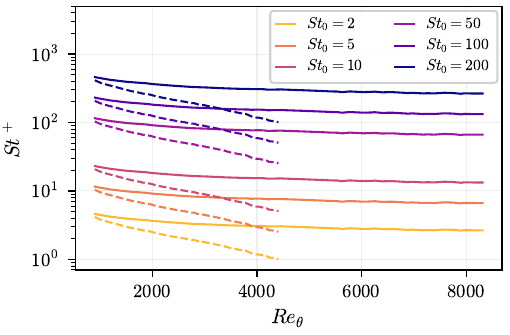}\hfill\panel{b}{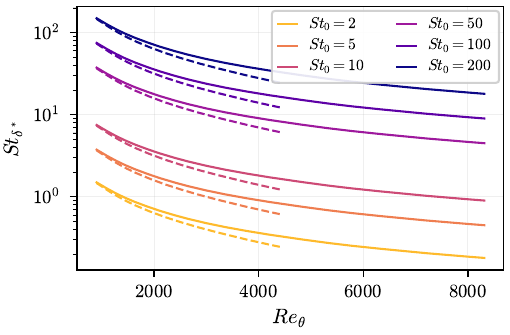}
    \caption{Particle response parameters of the baseline populations ($St_0=2$--$200$) against $Re_\theta$, neutral (solid) and stable (dashed): (a) $St^+$; (b) $St_{\delta^*}$.}
    \label{fig:stokes}
\end{figure}

The lower friction velocity and the larger shape factor of the stable case also change the response parameters of the particles (Fig.~\ref{fig:stokes}).
From their definitions, $St^+=St_0\,Re_0\,(u_\tau/U_w)^2$ and $St_{\delta^*}=St_0\,Re_0/(H\,Re_\theta)$, so that, for a given population, $St^+$ depends on the carrier flow only through the friction velocity and, at matched $Re_\theta$, $St_{\delta^*}$ depends on it only through the shape factor. Between $Re_\theta\approx2000$ and $4000$, $St^+$ decreases by about $15\,\%$ in the neutral case but halves in the stable case. In Fig.~\ref{fig:stokes}b, the two cases differ only by the ratio of their shape factors, from $1.13$ at $Re_\theta\approx2000$ to $1.30$ at $4000$.
Accordingly, we discuss the near-wall results also in terms of $St^+$ (Section~\ref{sec:near-wall}) and the outer-layer results in terms of $St_{\delta^*}$ (Section~\ref{sec:edge}), and in each region we examine how well these parameters characterize the particle response in the neutral and in the stratified layer.%

\subsection{Temporal evolution of particle distribution}\label{sec:profiles}

\begin{figure}[tp]
    \centering

    \includegraphics[width=\textwidth]{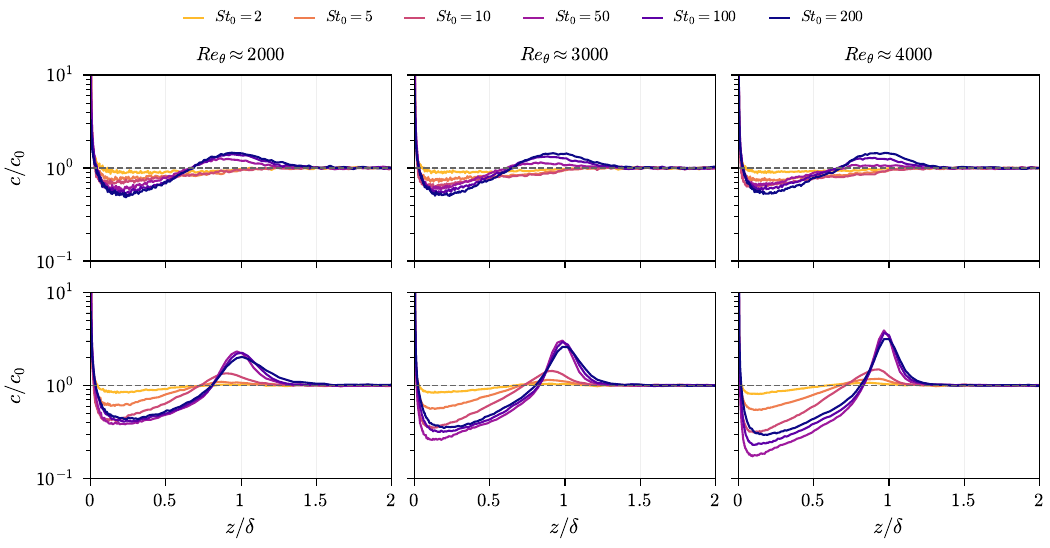}
    \caption{Concentration of the baseline populations ($St_0=2$--$200$, no settling) in outer scaling, $c/c_0$ against $z/\delta$, in the neutral (top row) and stable (bottom row) cases at matched $Re_\theta\approx2000$, $3000$ and $4000$ (left to right).}
    \label{fig:conc-outer}
\end{figure}

\begin{figure}[tp]
    \centering

    \includegraphics[width=\textwidth]{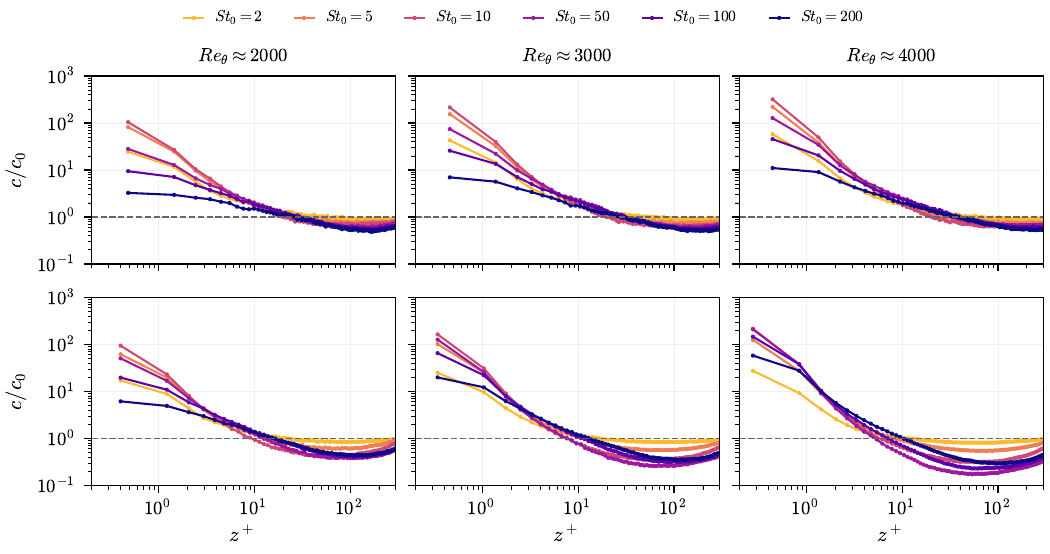}
    \caption{Concentration of the baseline populations ($St_0=2$--$200$, no settling) in inner scaling, $c/c_0$ against $z^+$, in the neutral (top row) and stable (bottom row) cases at matched $Re_\theta\approx2000$, $3000$ and $4000$ (left to right).}
    \label{fig:conc-wall}
\end{figure}

Unless stated otherwise, the following results concern the six baseline populations without settling.
Figures~\ref{fig:conc-outer} and~\ref{fig:conc-wall} show the concentration profiles of the baseline populations at $Re_\theta\approx2000$, $3000$, and $4000$, in outer and inner scaling, respectively. As the particles were released from a uniform concentration state, $c/c_0$ quantifies their redistribution since release. For non-settling particles, this state is preserved in the quiescent fluid above the layer until the growing layer reaches them. The flow therefore takes in particles from a uniform suspension above it, as a spatially developing layer takes them in from a free stream of fixed concentration~\citep{sardina2012}. Together with the particles already in the layer at release, which start from the same uniform concentration, these particles are then redistributed by the mechanisms discussed below.

\begin{figure}[tp]
    \centering
    \includegraphics[width=\textwidth]{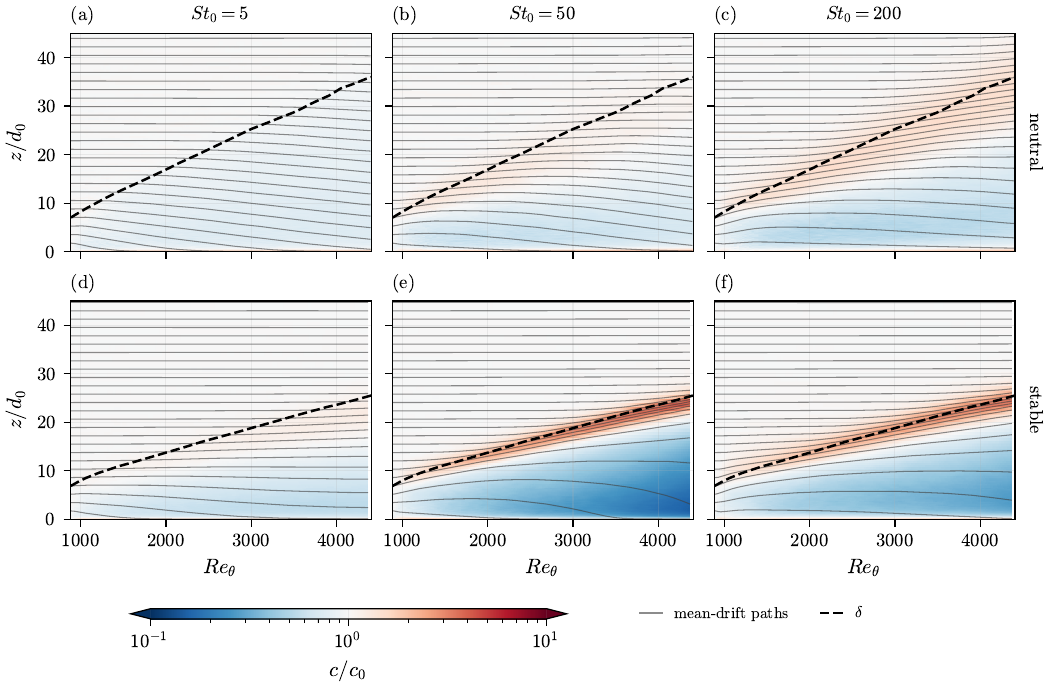}
    \caption{Concentration $c/c_0$ (colour, logarithmic scale) of the $St_0=5$, $50$, and $200$ populations (no settling) against $Re_\theta$ and $z/d_0$, in the neutral (top row) and stable (bottom row) cases. The dashed line is the boundary-layer thickness $\delta$. The grey lines are lines of constant cumulative count, along which the fraction of the population below a given height keeps its initial value; they start at heights spaced by $0.25\,\delta_r$, with $\delta_r$ the value of $\delta$ at release, and follow the mean wall-normal motion of each population.}
    \label{fig:drift-paths}
\end{figure}

As Fig.~\ref{fig:slices} already suggested, both flows show three regions within the layer, namely an accumulation at the wall, a depleted region in the lower part of the outer layer, and a concentration peak near the edge. These regions result from wall-normal particle drifts, due to turbophoresis~\citep{reeks1983} and to the biased sampling of the fluid velocity~\citep{Marchioli2002,johnson2020}, which carry particles towards the wall in the lower part of the layer and towards the edge in its upper part, and so deplete the region in between, initially at the uniform concentration $c_0$. Figure~\ref{fig:drift-paths} shows these drifts over the whole simulated range, through lines of constant cumulative particle count. These lines follow the mean wall-normal motion of a population rather than individual trajectories, since particles overtake one another. In both flows, the lines in the lower part of the layer descend towards the wall. In the upper part of the layer, they converge onto the edge in the stable case, most strongly for $St_0=50$ and $200$, whereas in the neutral case they rise only slightly and stay apart. The depth of this depleted region then reflects a balance between these drifts and the supply of particles from above (Section~\ref{sec:edge}).

In the neutral case, the outer profiles change little between $Re_\theta\approx2000$ and $4000$ (Fig.~\ref{fig:conc-outer}, top row). We call the minimum of the depleted region the trough, and its concentration $c_{\min}$. The trough lies at $0.1$--$0.2\,\delta$ and is overall deeper for more inertial particles. The most inertial populations ($St_0=100$ and $200$) also show a broad, modest-amplitude maximum near the edge, which we call the edge peak. For $St_0=50$, this peak lies lower in the layer, at $0.84$--$0.92\,\delta$, and fades as $Re_\theta$ increases, with $c/c_0=1.27$, $1.15$, and $1.08$ at the three $Re_\theta$. The same features appear in the spatially developing layer of \citet{sardina2012}, where the concentration minimum lies at about one displacement thickness from the wall and only the most inertial population has a maximum at the boundary-layer edge. There, the minimum forms because the shear layer is depleted while the concentration in the free stream above it stays fixed. Channel and pipe flows, which have no such free stream, show neither feature, since turbophoresis makes their concentration decrease monotonically from the wall to the centre~\citep{Marchioli2002,picano2009,sardina2012}.

The stable profiles differ from the neutral ones in two respects (Fig.~\ref{fig:conc-outer}, bottom row). First, the trough is deeper than in the neutral case at every $Re_\theta$, and it deepens further as $Re_\theta$ increases, most markedly for $St_0=50$ and $100$.
Second, a sharp edge peak forms at $0.97$--$0.98\,\delta$, where the density interface lies (Section~\ref{sec:carrier}). This peak is strongest for $St_0=50$--$200$, weak for $St_0=5$ and $10$, and absent for $St_0=2$. It grows with $Re_\theta$, and for $St_0=50$ it reaches $c/c_0=2.3$, $3.0$, and $3.9$ at $Re_\theta\approx2000$, $3000$, and $4000$. The stable profiles therefore keep evolving in outer scaling over the whole range. The stable edge peak is the clearest difference between the two flows, and Sections~\ref{sec:edge} and~\ref{sec:mechanism} analyse it.

In inner scaling (Fig.~\ref{fig:conc-wall}), the concentration in both flows increases steeply towards the wall through the buffer and viscous layers. This accumulation depends non-monotonically on inertia, as known from channel flows and spatially developing boundary layers, where it peaks at $St^+\approx20$--$25$~\citep{Marchioli2002,sardina2012,sardina2012a}. It is weaker for the smallest particles, which follow the fluid closely, and for the largest, which respond too slowly to the near-wall motions, and it is strongest for intermediate inertia. Because the concentration in the first bins depends on the bin thickness, Section~\ref{sec:near-wall} quantifies the near-wall accumulation with a bin-independent cumulative measure. Beyond the buffer layer, the profiles fall below $c/c_0=1$ and enter the depleted region seen in outer scaling, which is deeper in the stable case. Near the wall, the profiles of the two flows are qualitatively similar in inner units, and the accumulation is stronger in the neutral case (Section~\ref{sec:near-wall}).

\subsection{Near-wall particle dynamics}\label{sec:near-wall}

\begin{figure}[tp]
    \centering

    \includegraphics[width=\textwidth]{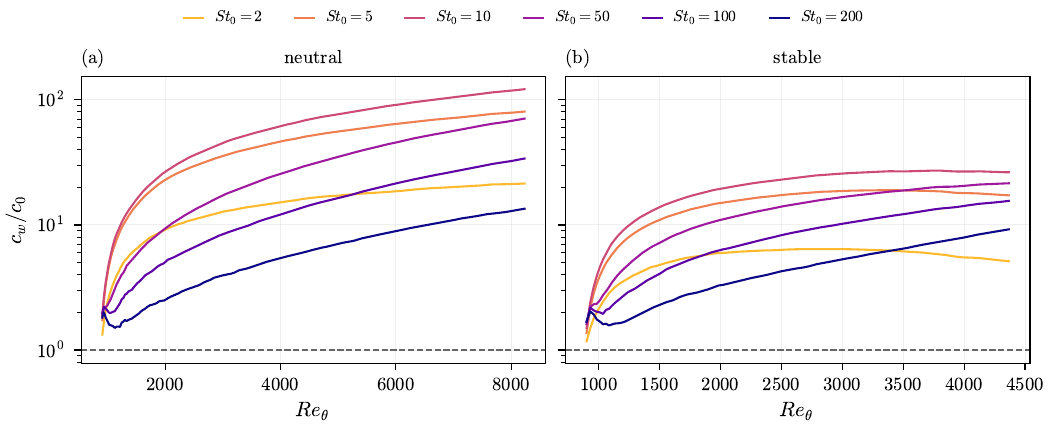}
    \caption{Near-wall concentration $c_w/c_0$ of the baseline populations ($St_0=2$--$200$, no settling) against $Re_\theta$: (a) neutral; (b) stable. $c_w$ is the mean concentration of particle centres below $z_c^+=5$, in the volume accessible to them; $c_w/c_0=1$ (dashed) is uniform. The neutral case is analysed to larger $Re_\theta$ (Section~\ref{sec:setup}).}
    \label{fig:excess}
\end{figure}

To quantify the near-wall accumulation, we use the near-wall concentration $c_w$, the mean concentration of particle centres within a distance $z_c$ of the wall, as in \citet{sardina2012}. We take $z_c^+=5$, the edge of the viscous sublayer\footnote{Since $c_w$ averages over this whole layer, it does not depend on the bin thickness of the profiles.}. In both flows, $c_w/c_0$ rises rapidly after release and then grows more slowly (Fig.~\ref{fig:excess}), as in the two accumulation phases that \citet{sardina2012} found after injecting particles into a spatially developing layer. It is largest for $St_0=10$ and, at $Re_\theta\approx4000$, reaches 62 in the neutral case and 27 in the stable case. In the neutral case, $c_w$ of every population grows over the whole range. In the stable case, $c_w$ of the two smallest sizes passes through a maximum and then decreases slowly, and that of $St_0=10$ levels off, while the more inertial populations are still accumulating at the last frames. \citet{sardina2012} anticipated this sequence for a developing boundary layer, in which $St^+$ decreases continuously. Each population reaches a maximum near-wall concentration and then, as its $St^+$ keeps decreasing, slowly approaches the tracer limit. Because $St^+$ is proportional to the skin-friction coefficient, which in a neutral layer decreases only slowly with $Re_\theta$, only one population reached this maximum in their simulation. The faster decrease of $St^+$ in the stable case (Section~\ref{sec:carrier}) accelerates the emergence of this maximum for the smallest particles.

\begin{figure}[tp]
    \centering

    \includegraphics[width=\textwidth]{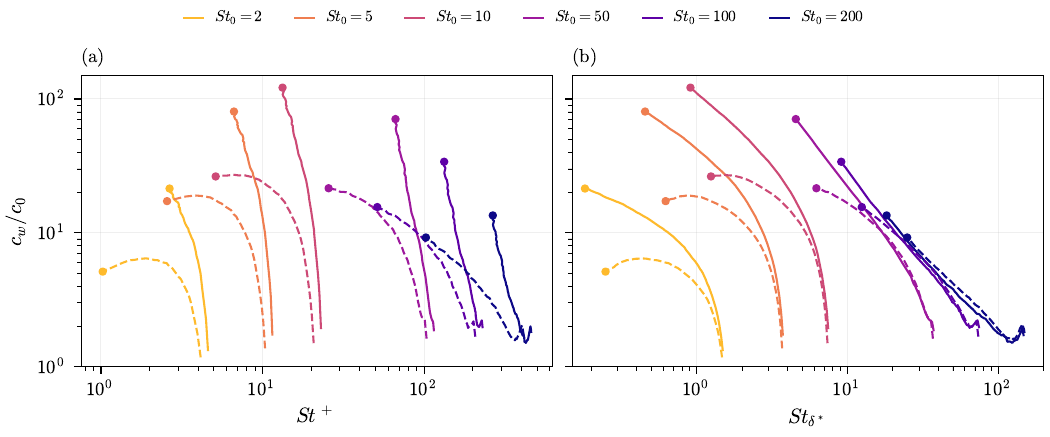}
    \caption{%
    Near-wall concentration $c_w/c_0$ ($z_c^+=5$) of the baseline populations against their instantaneous (a) $St^+$ and (b) $St_{\delta^*}$, neutral (solid) and stable (dashed). Each line follows one population in time; dots mark the last frame.}%
    \label{fig:excess-St}
\end{figure}

Part of the difference between the two flows comes from the lower $u_\tau$ of the stable flow, which gives every population a smaller $St^+$ than in the neutral flow at a prescribed $Re_\theta$. Plotted against $St^+$, however, the near-wall concentrations of the two cases do not collapse: where the $St^+$ ranges of a population overlap in the two flows, its $c_w/c_0$ is 3--6 times larger in the neutral case (Fig.~\ref{fig:excess-St}a). In the neutral case, each population follows an almost vertical path in this plane, because particles accumulate at the wall while $St^+$ decreases only slowly. In the stable case, the paths drift towards smaller $St^+$ as $c_w$ grows.
Each curve reflects both the time since release and the decrease of $St^+$, so $St^+$ alone does not characterize the near-wall concentration. \citet{sardina2012} likewise observed different accumulation for populations at the same local $St^+$ and attributed it to memory effects, which arise from the initial conditions combined with the inertial particle dynamics.

The near-wall concentration integrates in time a particle flux that involves two steps. Particles are first transferred from the outer layer towards the buffer layer, a step that depends on the outer-layer dynamics and hence on $St_{\delta^*}$. They then accumulate in the near-wall region, a step governed by $St^+$. Matching $St^+$ therefore matches only the second step. For the three most inertial populations, $c_w$ is mostly governed by the first step (Fig.~\ref{fig:excess-St}b) over the simulated range. Plotted against $St_{\delta^*}$, their near-wall concentrations lie close to one curve in each flow. For $St_{\delta^*}\gtrsim20$, the same population also has nearly the same $c_w$ in the neutral and stable cases, within about $10\,\%$, although its $St^+$ differs. For instance, $St_0=100$ has $c_w/c_0\approx10.5$ at $St_{\delta^*}\approx20$ in both flows, with $St^+\approx155$ in the neutral case and $90$ in the stable case. At smaller $St_{\delta^*}$, which $St_0=50$ reaches after $Re_\theta\approx2500$, $c_w$ grows more slowly in the stable case, and, at $St_{\delta^*}\approx10$, $c_w/c_0$ is 17 against 22 in the neutral case. This slower growth coincides with the weaker outer-layer turbulence of the stable case (Section~\ref{sec:mechanism}), which reduces the supply of particles towards the wall.
The near-wall concentrations of the size classes with $St_0\leq10$ collapse against neither $St^+$ nor $St_{\delta^*}$.

Because $St^+$ decreases with time, the population that accumulates most efficiently at the wall changes as the layer develops, and shifts towards larger $St_0$, faster in the stable case.
Since $c_w$ integrates the past accumulation, it follows this change with a delay (Fig.~\ref{fig:excess}). In the neutral case, $St^+$ of particles corresponding to $St_0=10$ stays between 13 and 23 over the whole range (Table~\ref{tab:particles}), and this population has the largest $c_w$ over most of the $Re_\theta$ window. In the stable case, $c_w$ is still largest for $St_0=10$, although its $St^+$ has fallen from about 20 shortly after release to about 6. Its near-wall concentration has, however, levelled off, while that of particles with $St_0=50$ keeps growing.

\begin{figure}[tp]
    \centering

    \includegraphics[width=\textwidth]{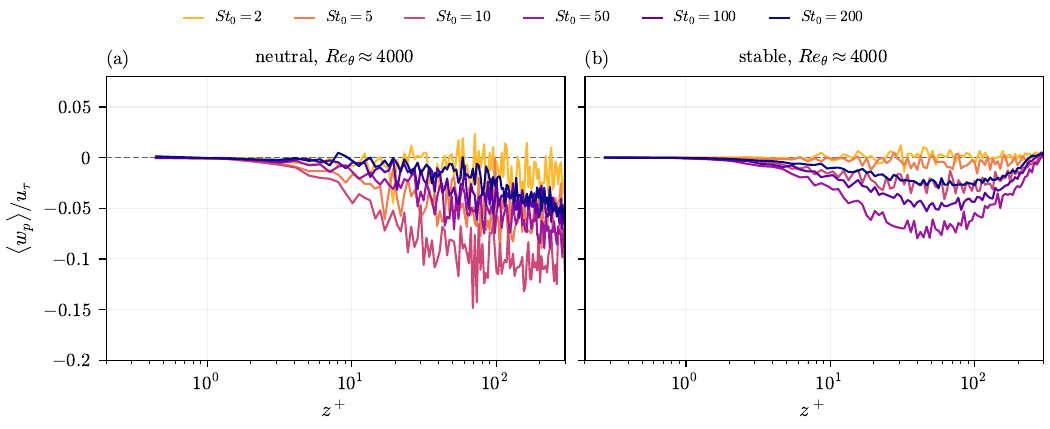}
    \caption{Mean wall-normal particle velocity $\langle w_p\rangle/u_\tau$ of the baseline populations ($St_0=2$--$200$, no settling) against $z^+$ at $Re_\theta\approx4000$, in the (a) neutral and (b) stable cases.}
    \label{fig:velocity-wall}
\end{figure}

\begin{figure}[tp]
    \centering

    \includegraphics[width=\textwidth]{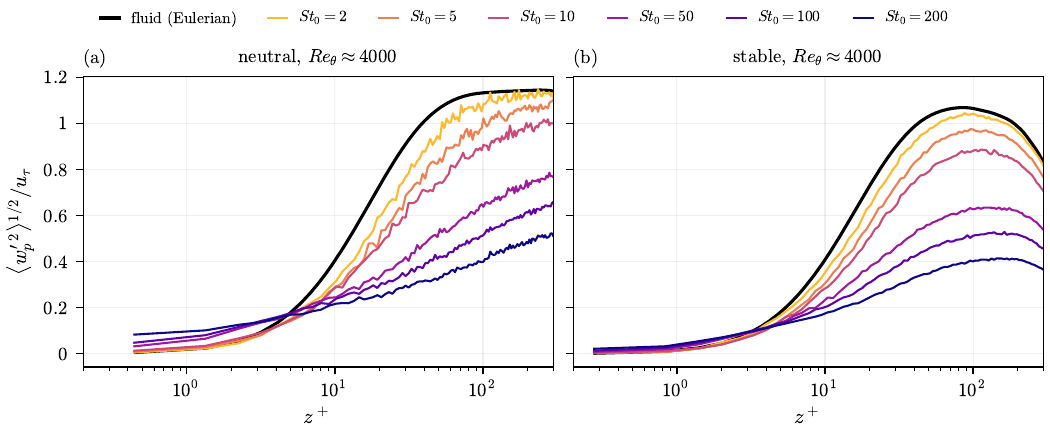}
    \caption{%
    Standard deviation of the wall-normal particle velocity $\langle w_p'^2\rangle^{1/2}/u_\tau$ of the baseline populations ($St_0=2$--$200$, no settling) against $z^+$ at $Re_\theta\approx4000$, compared with the Eulerian fluid value $\overline{w'^2}^{1/2}/u_\tau$ (black) in the (a) neutral and (b) stable cases.}
    \label{fig:velocity-fluct}
\end{figure}

The origin of the drift follows from splitting the mean particle velocity into the fluid velocity sampled by the particles and the slip velocity, $\langle w_p\rangle=\langle w_{f@p}\rangle+\langle w_p-w_{f@p}\rangle$. Near the wall, $\langle w_{f@p}\rangle$ is positive, up to $0.1\,u_\tau$ in the neutral case and $0.05\,u_\tau$ in the stable case, while $\langle w_p\rangle$ is negative (Fig.~\ref{fig:velocity-wall}). On average, the particles therefore sample fluid moving away from the wall. These are the low-speed, ejection-like regions in which inertial particles collect near walls~\citep{Marchioli2002,rouson2001}. \citet{johnson2020} showed that this biased sampling opposes the near-wall accumulation at low and moderate $St^+$. In our flows, the slip velocity (not shown) outweighs it and carries the whole downward drift, which is therefore an inertial, turbophoretic flux down the gradient of the wall-normal velocity variance~\citep{reeks1983}. The particle velocity fluctuations support this picture (Fig.~\ref{fig:velocity-fluct}). In the buffer layer, the particles filter the fluid fluctuations, more strongly for larger inertia. Below $z^+\approx3$, the fluctuations of the more inertial populations exceed the fluid value, most clearly in the neutral case, because these particles reach the viscous sublayer with the velocity acquired further from the wall.

\begin{figure}[tp]
    \centering

    \includegraphics[width=\textwidth]{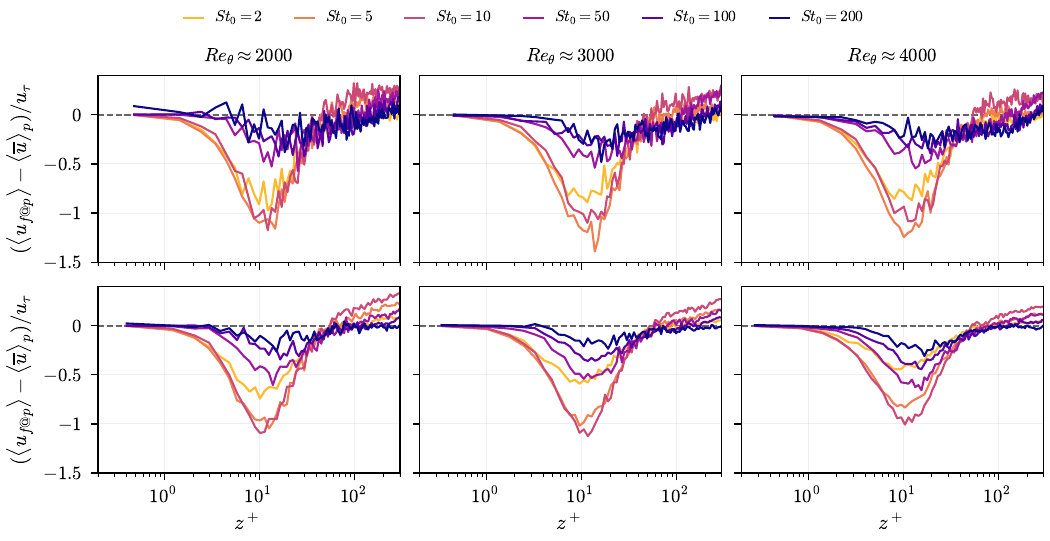}
    \caption{Streamwise fluid velocity seen by the baseline populations ($St_0=2$--$200$, no settling) relative to the mean carrier velocity at their heights $\langle\overline u\rangle_p$ (with $u=U_w-U$),
    plotted against $z^+$ in the neutral (top row) and stable (bottom row) cases at matched $Re_\theta\approx2000$, $3000$ and $4000$ (left to right). Negative values indicate sampling of low-speed streaks.}
    \label{fig:streaks}
\end{figure}

Once near the wall, the particles sample low-speed streaks (Fig.~\ref{fig:streaks}), so the streamwise fluid velocity they see is lower than the mean fluid velocity at their heights. This velocity deficit peaks at $z^+\approx10$ for the smallest particles, and in the interval $z^+\approx10$--$20$ for $St_0\geq50$. At $Re_\theta\approx4000$ (Fig.~\ref{fig:streaks}, right column), it is largest at intermediate inertia, with $1.2\,u_\tau$ for $St_0=5$ in the neutral case ($St^+\approx8$) and $1.0\,u_\tau$ for $St_0=10$ in the stable case ($St^+\approx6$). Experiments in high-Reynolds-number turbulent boundary layers also show preferential sampling of low-speed fluid~\citep{berk2020}, as do field measurements in the atmospheric surface layer~\citep{li2026convection}\footnote{Note that the positive $\langle w_{f@p}\rangle$ and the streamwise deficit both reflect this sampling, since low-speed streaks are regions of fluid moving away from the wall~\citep{Marchioli2002}.}. At equal $St_0$, the deficit of the smallest sizes is larger in the neutral case. Compared at the same $St^+$, the two flows and the three Reynolds numbers give similar deficits. It is $0.87$ and $0.83\,u_\tau$ at $St^+\approx3$ ($St_0=2$ neutral and $St_0=5$ stable, both at $Re_\theta\approx4000$), and $1.16$ and $1.12\,u_\tau$ at $St^+\approx9$ ($St_0=5$ neutral at $Re_\theta\approx2000$ and $St_0=10$ stable at $3000$). Within the stable case, $St_0=5$ at $Re_\theta\approx2000$ and $St_0=10$ at $4000$ both have $St^+\approx6$ and a deficit of about $1.0\,u_\tau$.
Since the streak sampling is set by $St^+$, the population that samples the streaks most strongly shifts towards larger $St_0$ as $St^+$ decreases with time, as for the drift. In the neutral case, where $St^+$ changes little, the deficits change little between $Re_\theta\approx2000$ and $4000$.
In the stable case, the deficit of $St_0=2$ decreases from $0.74$ to $0.44\,u_\tau$ as its $St^+$ falls from $2.5$ to $1.2$, while $St_0=10$, whose $St^+$ passes from 12 to 6, keeps the strongest sampling.
The local near-wall dynamics, namely the turbophoretic drift, the filtering of fluctuations, and the streak sampling, are thus similar in inner units in the two flows, and stratification acts on them mainly through $u_\tau$.

\subsection{Particle accumulation at the boundary-layer edge}\label{sec:edge}

\begin{figure}[tp]
    \centering

    \includegraphics[width=\textwidth]{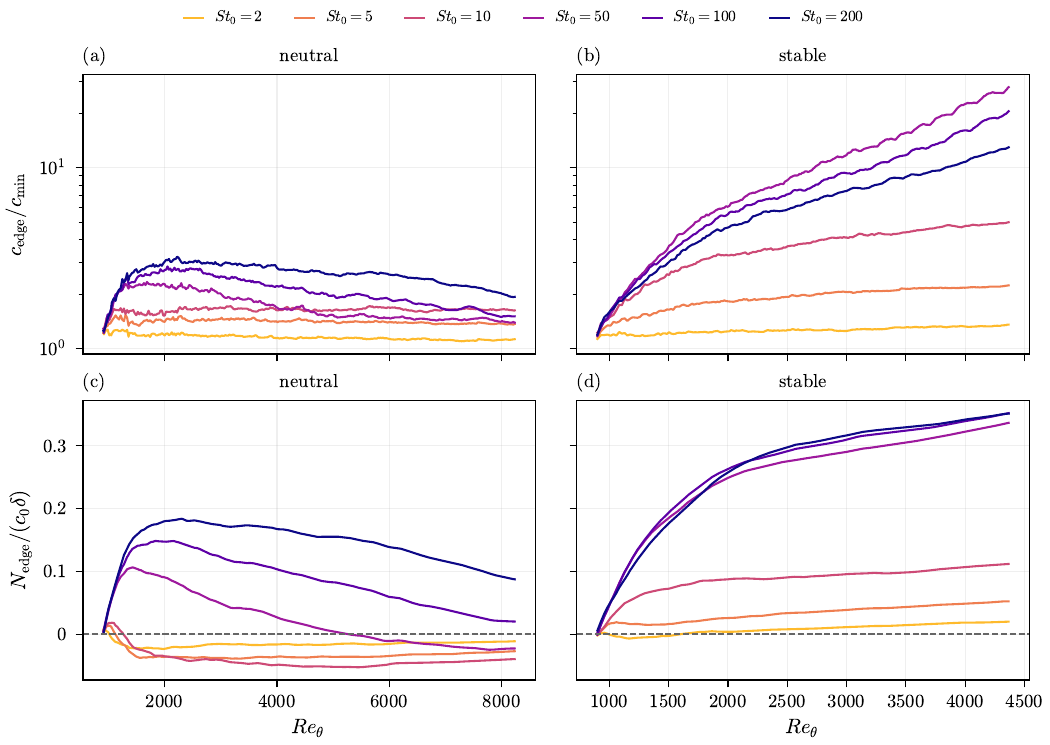}
    \caption{Ratio of the edge concentration peak to the outer-layer minimum, $c_{\mathrm{edge}}/c_{\min}$ (a,b), and edge excess $N_{\mathrm{edge}}/(c_0\delta)$, Eq.~\eqref{eq:edge-excess} (c,d), of the baseline populations ($St_0=2$--$200$, no settling) against $Re_\theta$: (a,c) neutral; (b,d) stable. The peak is taken in $0.8\leq z/\delta\leq1.5$, the trough minimum in $0.05\leq z/\delta\leq0.8$, and the excess is integrated over $|z-\delta|\leq0.3\,\delta$.}
    \label{fig:edge-trough}
\end{figure}

We now turn our attention to the accumulation of particles near the boundary-layer edge identified in Section~\ref{sec:profiles}. To quantify its temporal evolution, we consider the ratio $c_{\mathrm{edge}}/c_{\min}$, defined as the ratio of the edge peak concentration to the minimum concentration in the trough region; the search windows used to compute each quantity are given in the caption of Fig.~\ref{fig:edge-trough}. Both quantities are linked through the wall-normal drift of the particles in the outer layer, which carries particles out of the trough region towards both the wall and the edge. The ratio $c_{\mathrm{edge}}/c_{\min}$ therefore measures how strongly the outer layer redistributes particles towards the edge.

This ratio evolves very differently with $Re_\theta$ in the two cases (Fig.~\ref{fig:edge-trough}). In the neutral case, it rises after release for the largest particles ($St_0\geq50$), peaks near $Re_\theta\approx2000$--$2500$, and then decreases. Up to $Re_\theta\approx4000$, the ratio increases monotonically with $St_0$, so that the most inertial population has the strongest edge peak, as in the spatially developing layer of \citet{sardina2012}. Then, as the ratios of the most inertial particles keep decreasing, that of $St_0=50$ falls below that of $St_0=10$ at $Re_\theta\approx4150$, and the same is observed for $St_0=100$ at $Re_\theta\approx7000$ (Fig.~\ref{fig:edge-trough}a). In the stable case, in contrast, $c_{\mathrm{edge}}/c_{\min}$ grows monotonically over the whole range, and for all size classes. The ratio is the largest for $St_0 = 50$, with $c_{\mathrm{edge}}/c_{\min} \simeq 23$ at $Re_\theta \approx 4000$, i.e. more than ten times the corresponding value in the neutral case.

Since the height of the edge peak also depends on how widely the particles spread around the edge, we quantify the number of particles collected at the edge using the edge excess
\begin{equation}
    N_{\mathrm{edge}}=\int_{|z-\delta|\leq0.3\delta}(c-c_0)\,\mathrm dz,
    \label{eq:edge-excess}
\end{equation}
that is, the number of particles per unit wall area within $0.3\,\delta$ of the edge in excess of the initial uniform concentration (Fig.~\ref{fig:edge-trough}c,d). In the stable case, the three most inertial populations collect the same number of particles at the edge, within about $10\,\%$, over the whole range, although their peak concentrations differ. The lower peak of $St_0=200$ therefore results from a broader accumulation of the same number of particles. In the neutral case, $N_{\mathrm{edge}}$ of these populations reaches a maximum shortly after release, and then decreases, faster for smaller inertia.

\begin{figure}[tp]
    \centering

    \includegraphics[width=\textwidth]{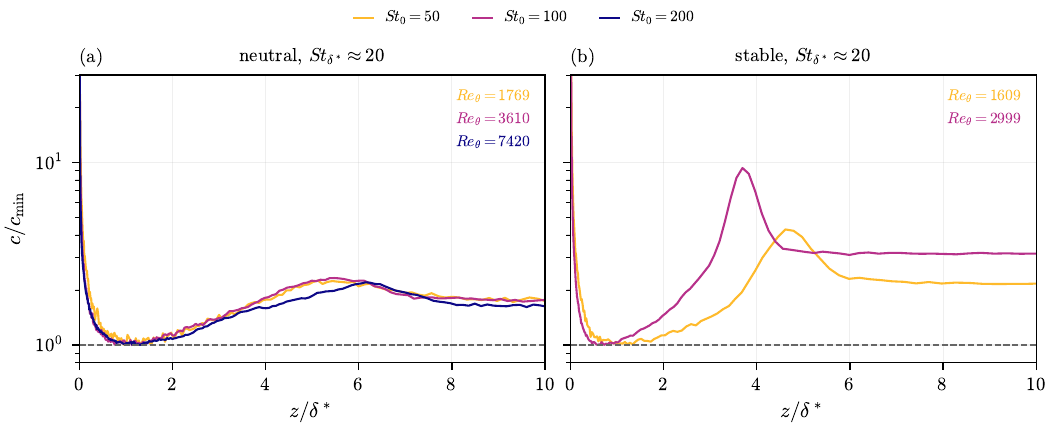}
    \caption{Concentration profiles scaled by the outer-layer minimum, $c/c_{\min}$, against $z/\delta^*$, of baseline populations taken at the frames where they reach $St_{\delta^*}\approx20$ (the corresponding $Re_\theta$ is given in each panel): (a) neutral, $St_0=50$, $100$, and $200$; (b) stable, $St_0=50$ and $100$ ($St_0=200$ does not reach $St_{\delta^*}\approx20$ in the stable run).}
    \label{fig:outer-similarity}
\end{figure}

In the neutral case, the dynamics of the particles in the outer layer is governed by the outer Stokes number $St_{\delta^*}$, as demonstrated in the spatially developing boundary layer by \citet{sardina2012}. In their study, the outer concentration profiles of different populations at different streamwise positions collapsed at matched local $St_{\delta^*}$, once the wall distance was scaled with $\delta^*$ and the concentration with its minimum value. In our neutral case, the populations $St_0=50$, $100$, and $200$ sweep overlapping ranges of $St_{\delta^*}$ at different times. Fig.~\ref{fig:outer-similarity}a shows that the outer profiles of these populations also collapse in the temporally developing framework once $z$ is scaled with $\delta^*$ and $c$ with $c_{\min}$. At $St_{\delta^*}\approx20$, which they reach at $Re_\theta\approx1800$, $3600$, and $7400$, the three profiles nearly coincide, with a maximum of $2.2$--$2.3\,c_{\min}$ at $z\approx5$--$6\,\delta^*$. In the stable case, the scaled concentration profiles at matched $St_{\delta^*}$ do not collapse (Fig.~\ref{fig:outer-similarity}b): at $St_{\delta^*}\approx20$, the concentration profiles of $St_0=50$ and $100$ peak around $4.3$ and $9.3\,c_{\min}$ at $z\approx4.6$ and $3.7\,\delta^*$, respectively. This result demonstrates that, in the stable case, $St_{\delta^*}$ is not able to capture the dynamics of the particles in the outer layer alone.
The stratification of the layer, which keeps increasing with time (Section~\ref{sec:carrier}), is a second parameter that a collapse would have to include. However, our attempts to use a Stokes number based on the buoyancy frequency or on the Obukhov length to achieve this collapse have not been successful. The appropriate scaling of the particle concentration profiles in the stratified outer layer therefore remains an open question.

The edge peaks of the two flows also lie at different heights: below the edge in the neutral case and almost at the edge in the stable case (Section~\ref{sec:profiles}). In a spatially developing layer, \citet{wei2024} found inertial particles accumulating just beneath the turbulent/non-turbulent interface, more so for larger inertia. They attributed this accumulation mainly to the centrifugal effect of the large outer vortices, combined with the barrier formed by the irrotational flow above, and found turbophoresis to play a secondary role. Accumulation near the edge of a turbulent layer is therefore a general feature, and the stable case stands out by its strength and continued growth. Section~\ref{sec:mechanism} analyses the possible underlying mechanisms.

\subsection{Mechanism of the enhanced edge accumulation under stable stratification}\label{sec:mechanism}

The stronger edge accumulation in the stable case can have two origins: a stronger upward drift of the particles, or a slower rise of the edge, so that the particles lag less behind it. To distinguish them, we first examine the wall-normal particle velocities in the outer layer and then compare the drift near the edge with the edge speed.

\begin{figure}[tp]
    \centering
    \includegraphics[width=\textwidth]{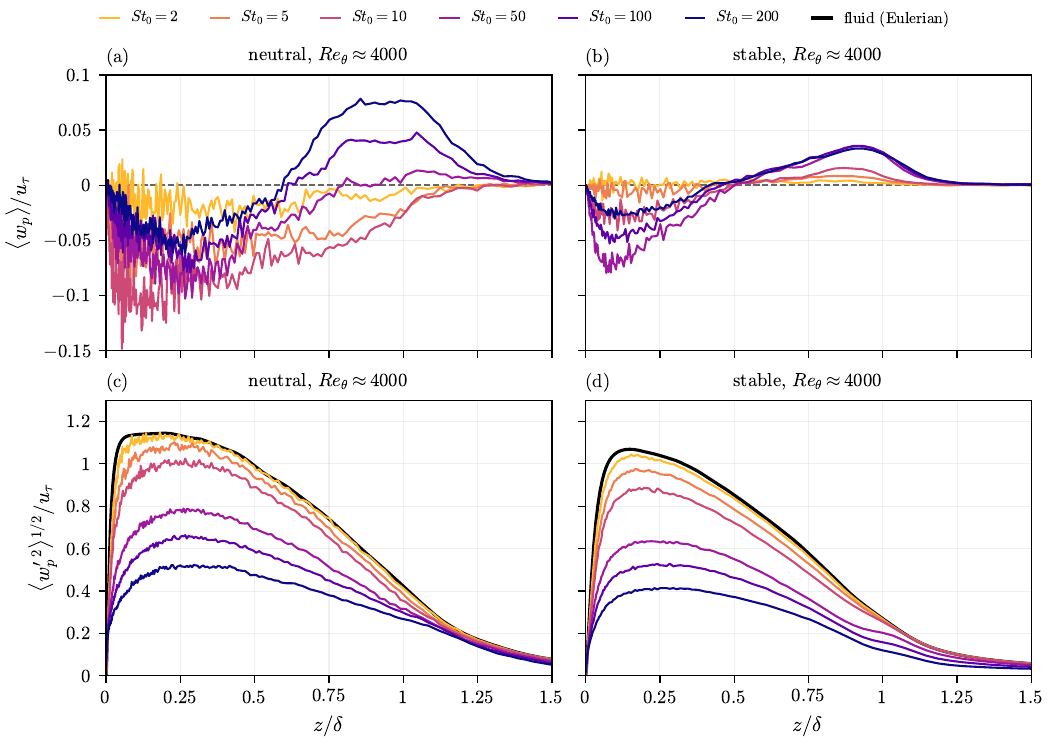}
    \caption{Wall-normal particle velocity statistics of the baseline populations ($St_0=2$--$200$, no settling) against $z/\delta$ at $Re_\theta\approx4000$, in the neutral (left) and stable (right) cases: (a,b) mean $\langle w_p\rangle/u_\tau$; (c,d) standard deviation $\langle w_p'^2\rangle^{1/2}/u_\tau$, with the Eulerian fluid value $\overline{w'^2}^{1/2}/u_\tau$ (black).}
    \label{fig:velocity-outer}
\end{figure}

In the outer layer, the inertial particles drift towards the wall in the lower part of the layer and towards the edge in its upper part, as illustrated in Fig.~\ref{fig:velocity-outer}. In the stable case (Fig.~\ref{fig:velocity-outer}b), the drift changes sign near mid-height ($z\approx0.5\,\delta$) for all $St_0$. Conversely, in the neutral case (Fig.~\ref{fig:velocity-outer}a), the change of sign occurs higher for $St_0\geq50$, between about $0.6$ and $0.9\,\delta$, and the smaller particles drift towards the wall throughout the outer layer and above the edge. This downward drift above the edge suggests that the smallest particles are carried into the layer by the large eddies that entrain the fluid from above. The drift therefore depends more strongly on inertia in the neutral case, in sign and in magnitude.
The wall-normal velocity fluctuations of the outer layer, of both the fluid and the particles, are weaker in the stable case, even when scaled by $u_\tau$ (Fig.~\ref{fig:velocity-outer}c,d).

Two mechanisms can drive particles towards the edge. First, turbophoresis~\citep{reeks1983} carries inertial particles down the gradient of the wall-normal velocity variance, which decreases towards the edge (Fig.~\ref{fig:velocity-outer}c,d).
Second, particles can preferentially sample upward- or downward-moving fluid, for instance because inertial particles are centrifuged out of vortical regions~\citep{maxey1987}, which near the edge carries them towards the irrotational fluid above the layer~\citep{wei2024}.
These contributions can be analysed with the plane-averaged wall-normal momentum balance of the particles, as in \citet{johnson2020}. For the populations without settling, averaging the wall-normal component of Eq.~\eqref{eq:particle-velocity} over the particles at height $z$, assuming Stokes drag, and combining it with particle conservation gives
\begin{equation}
    \langle w_p\rangle=\langle w_{f@p}\rangle
    -\tau_p\,\partial_z\langle w_p'^2\rangle
    -\tau_p\langle w_p'^2\rangle\,\partial_z\ln c
    -\frac{\tau_p}{c}\left[\partial_t\left(c\langle w_p\rangle\right)+\partial_z\left(c\langle w_p\rangle^2\right)\right],
    \label{eq:drift-budget}
\end{equation}
where $w_p'=w_p-\langle w_p\rangle$.
The terms on the right-hand side correspond to the sampled fluid velocity, turbophoretic drift, diffusion down the concentration gradient, and the unsteady and advective remainder\footnote{In the statistically stationary channel flow of \citet{johnson2020}, $\langle w_p\rangle$ and the remainder vanish, and Eq.~\eqref{eq:drift-budget} reduces to their steady balance.}. The sampled fluid velocity $\langle w_{f@p}\rangle$ contains every correlation between particle positions and the wall-normal fluid motion, including the centrifugal ejection of the particles out of vortical regions and any other preferential sampling of upward- or downward-moving fluid. The diffusive term is directed away from the edge peak on both sides, and thus tends to spread the accumulation.

\begin{figure}[tp]
    \centering
    \includegraphics[width=\textwidth]{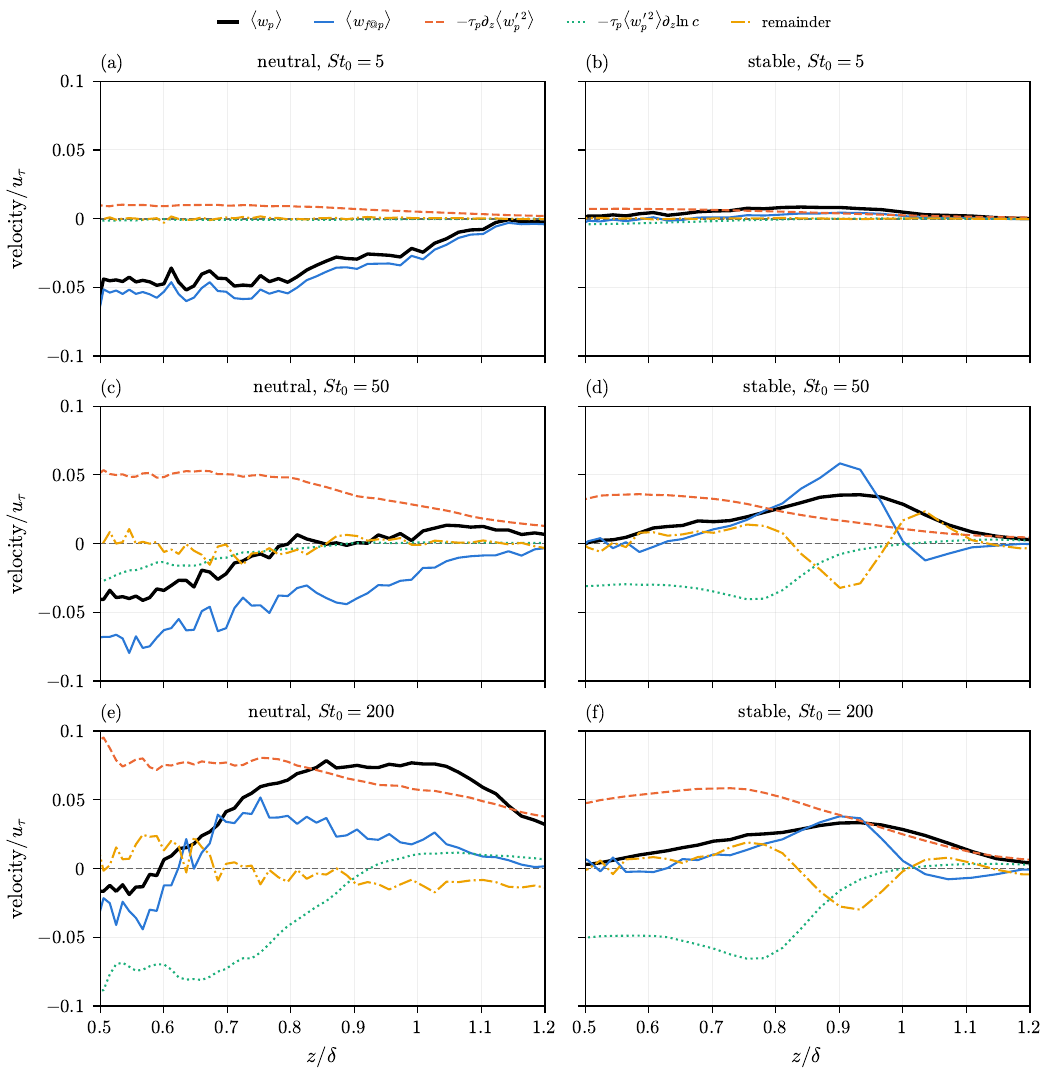}
    \caption{Terms of the plane-averaged wall-normal momentum balance of the particles, Eq.~\eqref{eq:drift-budget}, at $Re_\theta\approx4000$, scaled by $u_\tau$, against $z/\delta$, for $St_0=5$ (a,b), $St_0=50$ (c,d), and $St_0=200$ (e,f), in the neutral (left) and stable (right) cases.}%
    \label{fig:drift-decomposition}
\end{figure}

Figure~\ref{fig:drift-decomposition} shows the different terms of Eq.~\eqref{eq:drift-budget} near the edge at $Re_\theta\approx4000$ for three size classes. The remainder, the last term of Eq.~\eqref{eq:drift-budget}, contains the rate of change of the mean particle flux $c\langle w_p\rangle$ and its transport by the mean particle velocity, both multiplied by $\tau_p/c$. We evaluate it as the difference between $\langle w_p\rangle$ and the three other terms, so that it also contains the departure of the drag from the Stokes law. The particles with $St_0=5$ nearly follow the fluid (Fig.~\ref{fig:drift-decomposition}a,b): turbophoresis is weak, and their mean velocity follows the sampled fluid velocity. In the neutral case, they drift towards the wall with the fluid they sample, which is carried into the layer by the large entraining eddies, whereas in the stable case, entrainment is weak and the wall-normal velocities of both phases are small. For $St_0=50$ (Fig.~\ref{fig:drift-decomposition}c,d), turbophoresis drives the particles towards the edge in both flows, more strongly in the neutral case (as inferred from Fig.~\ref{fig:velocity-outer}c,d), but the sampled fluid velocity has opposite signs in the two flows. In the neutral case, the particles sample downward-moving fluid, which cancels the turbophoretic drift. In the stable case, $\langle w_{f@p}\rangle$ is positive and peaks just below the edge, although the Eulerian mean wall-normal velocity vanishes at every height. The particles thus sample upward-moving fluid, such as the bulges of turbulent fluid that rise into the interface. Diffusion and the remainder, which is significant only around the edge peak where the concentration changes rapidly, reduce this drift, but the net drift remains directed towards the edge. For $St_0=200$ (Fig.~\ref{fig:drift-decomposition}e,f), the neutral particles also sample upward-moving fluid, suggesting that their response time is too long for them to be carried down efficiently by the entraining eddies, and that they instead remain in the rising bulges that carry them towards the edge. Together with a stronger turbophoresis, this gives a neutral drift about twice as large as the stable one. In the stable case, the stronger turbophoretic drift is largely compensated by diffusion, and the drift is about the same as for $St_0=50$.

\begin{figure}[tp]
    \centering

    \includegraphics[width=\textwidth]{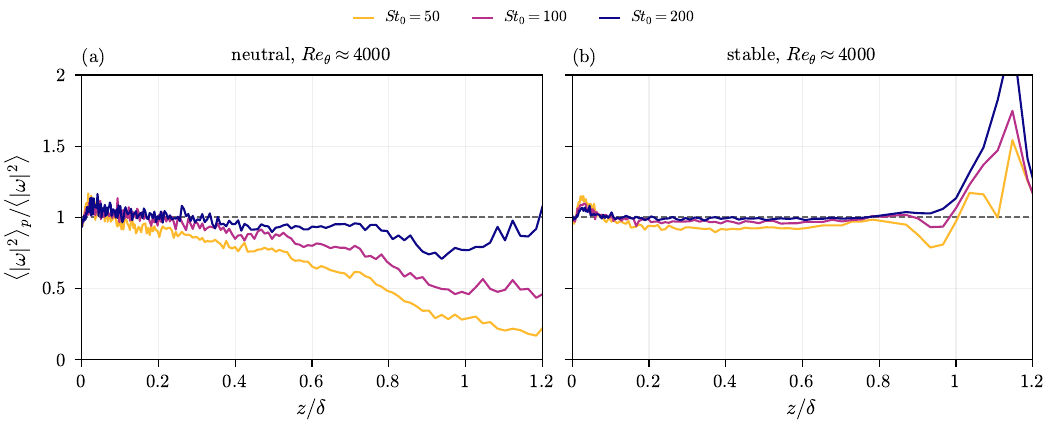}
    \caption{Ratio of the enstrophy seen by the particles to the plane-averaged enstrophy, $\langle|\omega|^2\rangle_p/\overline{|\omega|^2}$, against $z/\delta$ for $St_0=50$, $100$, and $200$ at $Re_\theta\approx4000$: (a) neutral; (b) stable. Values below one indicate that the particles avoid vortical fluid.}
    \label{fig:vorticity-sampling}
\end{figure}

Near the edge, the particles of the neutral case also avoid vortical fluid, most strongly for $St_0=50$ (Fig.~\ref{fig:vorticity-sampling}a). The mean downward motion and the avoidance of vortical fluid have a common origin. In the band $0.8\leq z/\delta\leq0.95$, below the mean edge, the turbulent/non-turbulent interface is strongly corrugated, and the band also contains irrotational, particle-rich fluid from above the layer that is being entrained into it and therefore moves downward. In the stable case, where little fluid is entrained, particles do not preferentially sample or avoid vortical fluid below the edge (Fig.~\ref{fig:vorticity-sampling}b). Just above the edge, the most inertial particles are found preferentially in the few turbulent bulges that rise past it, the only vortical fluid there. Turbophoresis and the avoidance of vortical fluid are thus both stronger in the neutral case. Still, the upward drift itself is not systematically stronger in the stable case: it is larger than the neutral one for $St_0=50$ and smaller for $St_0=100$ and $200$. A stronger drift therefore does not by itself explain the stronger edge accumulation of the stable case.

\begin{figure}[tp]
    \centering

    \panel{a}{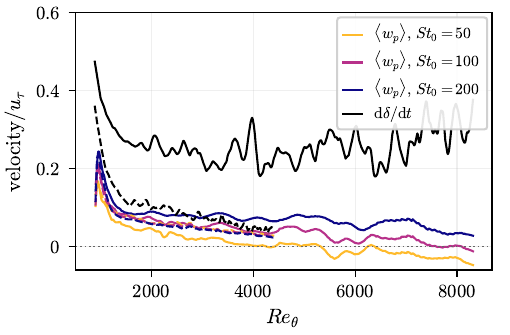}\hfill\panel{b}{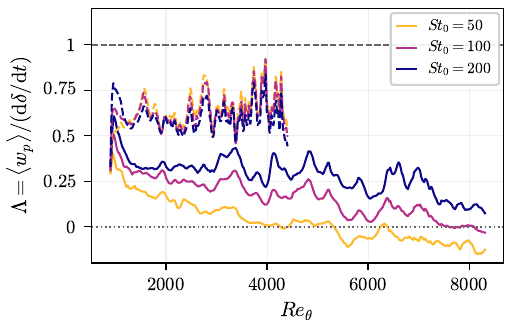}
    \caption{Mean wall-normal particle velocity $\langle w_p\rangle/u_\tau$, averaged over $0.8\leq z/\delta\leq0.95$, and edge speed $(\mathrm d\delta/\mathrm dt)/u_\tau$ for $St_0=50$, $100$ and $200$ (no settling) in the neutral (solid) and stable (dashed) cases: (a) individual contributions; (b) their ratio $\Lambda=\langle w_p\rangle/(\mathrm d\delta/\mathrm dt)$, against $Re_\theta$.}
    \label{fig:lambda}
\end{figure}

\begin{figure}[tp]
    \centering
    \includegraphics[width=0.49\textwidth]{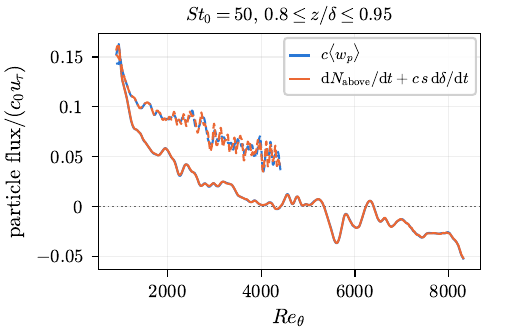}
    \caption{Particle flux through the band $0.8\leq z/\delta\leq0.95$ for $St_0=50$ against $Re_\theta$, in the neutral (solid) and stable (dashed) cases, computed from the mean particle velocity, $c\langle w_p\rangle$ (blue), and from the change of the number of particles above planes that follow the edge, $\mathrm dN_\mathrm{above}/\mathrm dt+c\,s\,\mathrm d\delta/\mathrm dt$ (Eq.~\eqref{eq:Nabove_rate}, orange), both averaged over the planes of the band. The two estimates agree closely, and their lines nearly overlap.}
    \label{fig:flux-check}
\end{figure}

The edge speed (Section~\ref{sec:carrier}), in contrast, differs much more between the flows than the drift does. We compare the two through the ratio
\begin{equation}
    \Lambda=\frac{\langle w_p\rangle}{\mathrm d\delta/\mathrm dt},
    \label{eq:lambda}
\end{equation}
with $\langle w_p\rangle$ averaged over the band $0.8\leq z/\delta\leq0.95$ (Fig.~\ref{fig:lambda}). The ratio $\Lambda$ compares the net migration of the particles with the advance of the edge, which particle conservation makes precise. Consider a plane $z_s(t)=s\delta(t)$ that moves with the edge, and the number of particles per unit wall area above it, $N_\mathrm{above}(t)=\int_{z_s}^{L_z}c\,\mathrm dz$. With the plane-averaged conservation equation $\partial_tc+\partial_zJ=0$, where $J=c\langle w_p\rangle$ is the particle flux,
\begin{equation}
    \frac{\mathrm dN_\mathrm{above}}{\mathrm dt}=J(s\delta)-c(s\delta)\,s\frac{\mathrm d\delta}{\mathrm dt}=c(s\delta)\frac{\mathrm d\delta}{\mathrm dt}\left(\Lambda-s\right),
    \label{eq:Nabove_rate}
\end{equation}
with $\Lambda$ evaluated locally at $z=s\delta$. The first term is the net particle flux through the plane, and the second the apparent change of $N_\mathrm{above}$ due to the motion of the plane. Particles that keep a fixed position $z/\delta$ in the band have $\Lambda=s\approx0.8$--$0.95$; for smaller $\Lambda$, the edge overtakes them and the number of particles above the plane decreases. Rearranged as $J=\mathrm dN_\mathrm{above}/\mathrm dt+c\,s\,\mathrm d\delta/\mathrm dt$ and averaged over the planes of the band, Eq.~\eqref{eq:Nabove_rate} also gives the particle flux from the particle positions alone, without using their velocities. For $St_0=50$, this estimate agrees closely with $c\langle w_p\rangle$ in both flows (Fig.~\ref{fig:flux-check}), so the band-averaged $\langle w_p\rangle$ used in $\Lambda$ measures the net transport of particles towards the edge.

In the neutral case, $\Lambda$ stays below about $0.4$ and decreases with $Re_\theta$ (Fig.~\ref{fig:lambda}b). The edge advances faster than the particles drift and leaves them behind, so they are re-absorbed into the layer. For $St_0=50$, the drift in the band vanishes near $Re_\theta\approx4000$ and is then directed towards the wall (Fig.~\ref{fig:lambda}a). In the stable case, $\Lambda\approx0.6$--$0.7$ for the three size classes and over the whole range. It appears that $\Lambda$ does not depend on inertia for $St_0=50$--$200$, which indicates that the drift is limited by the edge itself: particles that reach the interface cannot rise faster than the edge does, as the turbulence that drives them is confined below.
The smaller particles do not reach this limit. Naturally, the drift requires inertia, since particles that follow the fluid are mixed down the concentration gradient; it nearly vanishes for $St_0=2$. For $St_0\leq10$, the drift in the band is several times weaker than for $St_0=50$--$200$, so that the edge leaves these particles behind, as in the neutral case, and their edge excess remains small (Fig.~\ref{fig:edge-trough}d).

\begin{figure}[tp]
    \centering
    \includegraphics[width=\textwidth]{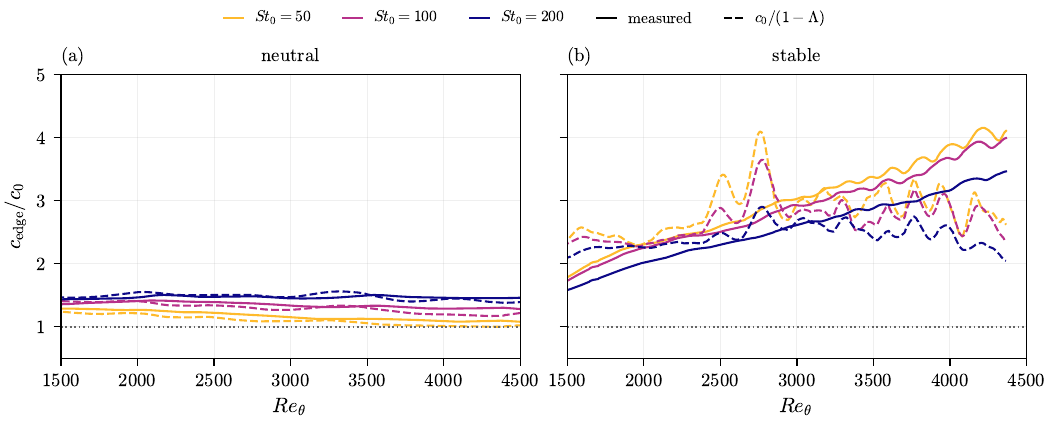}
    \caption{Edge peak $c_{\mathrm{edge}}/c_0$ of the populations $St_0=50$, $100$, and $200$ (no settling) against $Re_\theta$, measured (solid) and estimated as $c_0/(1-\Lambda)$, Eq.~\eqref{eq:c_edge_lambda} (dashed): (a) neutral; (b) stable. The peak is taken in $0.8\leq z/\delta\leq1.5$, and $\Lambda$ uses $\langle w_p\rangle$ averaged over $0.8\leq z/\delta\leq0.95$ and the edge speed from a cubic fit of $\ln\delta$ against $\ln t$, both averaged over 11 consecutive frames.}
    \label{fig:edge-jump}
\end{figure}

Interestingly, it can be shown that the ratio $\Lambda$ also sets the height of the edge peak. Treating the edge as a thin interface that rises at $\mathrm d\delta/\mathrm dt$, and in which particles do not accumulate, the particle flux relative to the interface, $c\,(\langle w_p\rangle-\mathrm d\delta/\mathrm dt)$, must be the same just below and just above it, as Eq.~\eqref{eq:Nabove_rate} shows when applied to two planes on either side of a thin edge, so that
\begin{equation}
    \frac{c_-}{c_+}=\frac{\mathrm d\delta/\mathrm dt-\langle w_p\rangle_+}{\mathrm d\delta/\mathrm dt-\langle w_p\rangle_-},
    \label{eq:edge-jump}
\end{equation}
where the subscripts $-$ and $+$ denote values just below and just above the edge. Without settling, the particles above the edge move little, so that $c_+\approx c_0$ and the concentration below the edge is about
\begin{equation}
    c_{\mathrm{edge}}\approx\frac{c_0}{1-\Lambda}.
    \label{eq:c_edge_lambda}
\end{equation}
The particles that the rising edge overtakes thus gather just below it, because their upward drift prevents them from falling far behind, and the more so as $\Lambda$ approaches one. With $\Lambda$ evaluated as in Eq.~\eqref{eq:lambda}, Eq.~\eqref{eq:c_edge_lambda} reproduces the edge peaks of the neutral case within $10\,\%$ (Fig.~\ref{fig:edge-jump}a), where $\Lambda\lesssim0.4$ allows at most $c_{\mathrm{edge}}\approx1.7\,c_0$. In the stable case, $\Lambda\approx0.6$--$0.7$ gives $c_{\mathrm{edge}}\approx2.5$--$3.3\,c_0$, and Eq.~\eqref{eq:c_edge_lambda} captures the growth of the peak up to $Re_\theta\approx3000$ (Fig.~\ref{fig:edge-jump}b). Later, the prediction levels off while the measured peak keeps growing, as particles accumulate within the interface region itself, which Eq.~\eqref{eq:c_edge_lambda} neglects.

\begin{figure}[tp]
    \centering
    \includegraphics[width=0.49\textwidth]{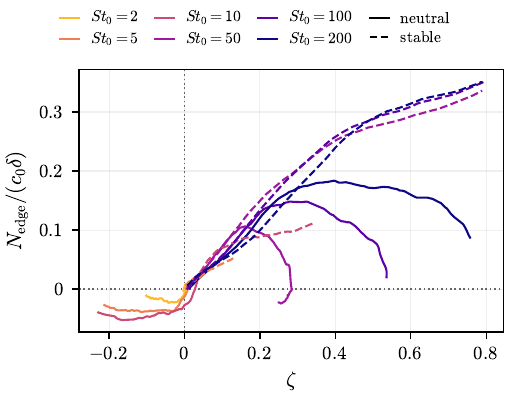}
    \caption{Edge excess $N_{\mathrm{edge}}/(c_0\delta)$  (Eq.~\eqref{eq:edge-excess}) against the cumulative drift $\zeta$ (Eq.~\eqref{eq:cumulative-drift}), with $\langle w_p\rangle$ averaged over $0.8\leq z/\delta\leq0.95$, of the baseline populations ($St_0=2$--$200$, no settling) in the neutral (solid) and stable (dashed) cases, from release to the last frame analysed.}
    \label{fig:edge-excess-drift}
\end{figure}

The edge excess $N_{\mathrm{edge}}$ (Eq. \eqref{eq:edge-excess}) and the wall-normal drift are in fact directly related in the stable case. We define the cumulative drift
\begin{equation}
    \zeta(t)=\int_{t_r}^{t}\frac{\langle w_p\rangle}{\delta}\,\mathrm dt',
    \label{eq:cumulative-drift}
\end{equation}
with $\langle w_p\rangle$ averaged over the band as in Eq.~\eqref{eq:lambda}, which counts the distance drifted by the particles of the band since release in boundary-layer thickness units. In the stable case, the edge excess of the different populations lies close to a single curve against $\zeta$ (Fig.~\ref{fig:edge-excess-drift}), of which the smaller sizes cover only the initial part. The number of particles collected at the edge is thus set by how far the particles have drifted towards it, independently of their inertia. Since $\Lambda$ is nearly constant for $St_0=50$--$200$, $\zeta\approx\Lambda\ln(\delta/\delta_r)$, with $\delta_r$ the boundary-layer thickness at release, so that their edge excess depends only on the growth of the layer since release. In the neutral case, the populations $St_0=50$--$200$ follow the same curve shortly after release and then leave it: their edge excess decreases while $\zeta$ keeps growing, as the edge leaves the particles behind. The more inertial populations drift upward longer (Fig.~\ref{fig:lambda}a), and therefore keep a larger excess, so that the neutral edge peak grows with inertia.

The edge peak of the stable case thus forms from particles that drift upward towards a slowly rising interface, which also limits their return into the layer. Both effects follow from the suppression of entrainment at a stratified interface~\citep{pawlak2000}, which slows the advance of the edge (Section~\ref{sec:carrier}) and weakens the reinjection of particles into the turbulent region. In the neutral case, the downward-moving and low-vorticity fluid that the particles sample near the edge (Figs.~\ref{fig:drift-decomposition}c and~\ref{fig:vorticity-sampling}a) is consistent with the re-entrainment of particles into the layer.

\subsection{Effect of settling and lift}\label{sec:settling}

\begin{figure}[tp]
    \centering
    \includegraphics[width=\textwidth]{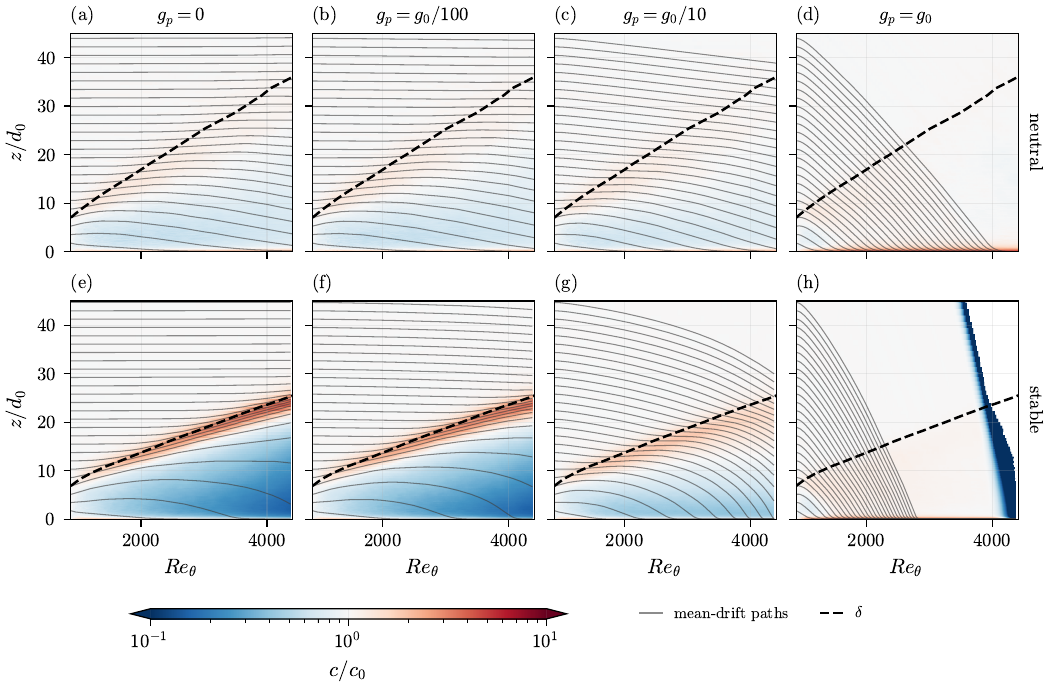}
    \caption{Concentration $c/c_0$ (colour, logarithmic scale) and mean-drift paths (grey, as in Fig.~\ref{fig:drift-paths}) of the $St_0=50$ population without settling (a,e) and of its settling clones with $g_p=g_0/100$ (b,f), $g_0/10$ (c,g), and $g_0$ (d,h), where $g_0d_0/U_w^2=4\times10^{-4}$, against $Re_\theta$ and $z/d_0$, in the neutral (top row) and stable (bottom row) cases. The dashed line is $\delta$, and the dark band in (h) is the top of the particle cloud, above which no particles remain.}
    \label{fig:settling-paths}
\end{figure}

As announced in Section~\ref{sec:setup}, we now add settling and lift to the picture obtained for the baseline populations. The three settling clones of the $St_0=50$ population share its initial positions and velocities, so the comparison holds particle by particle. In the stable case at $Re_\theta\approx4000$, their settling speeds $w_s=\tau_pg_p$ are about $0.01$, $0.1$, and $1\,u_\tau$, from the weakest to the strongest settling, and about $40\,\%$ lower in the neutral case, where $u_\tau$ is larger. Figure~\ref{fig:settling-paths} shows their concentration and mean-drift paths. The weakest settling hardly changes them in either flow whereas, with the strongest settling, all paths reach the wall.

\begin{figure}[tp]
    \centering

    \includegraphics[width=\textwidth]{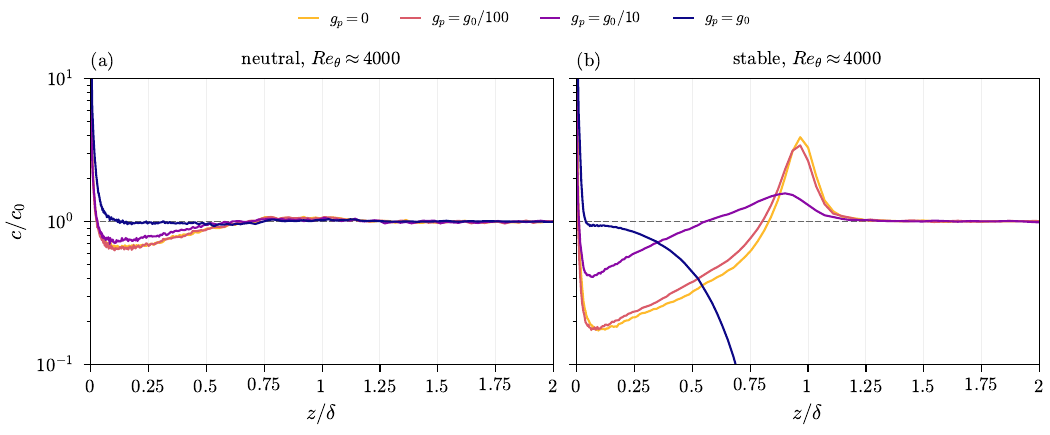}
    \caption{Concentration in outer scaling of the $St_0=50$ population without settling and of its settling clones ($g_p=g_0/100$, $g_0/10$, and $g_0$, defined in Fig.~\ref{fig:settling-paths}), at $Re_\theta\approx4000$: (a) neutral; (b) stable.}
    \label{fig:settling-edge}
\end{figure}

Figure~\ref{fig:settling-edge} compares the concentration profiles of these populations at $Re_\theta\approx4000$. In the stable case, the weakest settling ($g_p=g_0/100$) barely lowers the edge peak (Fig.~\ref{fig:settling-edge}b). At $g_p=g_0/10$, the settling speed $w_s\approx0.1\,u_\tau$ is comparable to the drift and to the edge speed (Fig.~\ref{fig:lambda}a), and the peak is reduced by more than half and moves below the edge. Settling lowers the particle velocity by $w_s$ on both sides of the edge, so that, by Eq.~\eqref{eq:edge-jump}, the peak fades once $w_s$ becomes comparable to the edge speed, a few hundredths of $u_\tau$ in the stable case. With the strongest settling ($g_p=g_0$), the particles have had time to settle through the whole height of the stable domain, and the outer layer is empty. In the neutral case, no peak forms at any settling level. Settling also refills the trough, because the suspension above the layer supplies particles at the rate $c_0w_s$, which crosses the outer layer faster than the drifts can deplete it once $w_s$ exceeds them. The trough is thus partly refilled at $g_p=g_0/10$ in both flows, and disappears at $g_p=g_0$ in the neutral case, where the particles above the layer have not yet all settled. Settling acts more strongly in the stable case also because, at matched $Re_\theta$, its particles have been released, and therefore exposed to settling, for longer. At $Re_\theta\approx4000$, the settling distance since release, $w_s(t-t_r)$, of the particles with $g_p=g_0/10$ is about half the boundary-layer thickness in the stable case, against a seventh in the neutral case.

Since $w_s/u_\tau=1/Fr_p$, the strongest settling corresponds to $Fr_p\approx1.2$ for the particles with $St_0=50$ at $Re_\theta\approx4000$ in the stable case, a value within the range $Fr_p\approx0.4$--$1.9$ of the sandstorm measurements of \citet{liu2023}. In those measurements, the suspension is sustained by continuous emission from the ground, which our simulations do not include. Without such a source, particles at $Fr_p=O(1)$ settle out of the layer within a few eddy turnover times. Reproducing the equilibrium of a sustained sandstorm would require a particle source at the ground, which we leave for future work.

Finally, we assessed the effect of the shear-induced lift force. In turbulent channel flow without gravity, lift reduces the near-wall accumulation of inertial particles, by a factor of 2--3 at $d_p^+\approx3$~\citep{costa2020} and still noticeably at $d_p^+=0.1$~\citep{gao2024}. Here, the populations $St_0=50$ and $100$ with the strongest settling were also simulated with the lift force of Eq.~\eqref{eq:lift}. Lift lowers their near-wall concentration by a few per cent shortly after release, and by less than $3\,\%$ from $Re_\theta\approx2000$ onwards, and leaves their concentration profiles unchanged. These populations settle several times faster than the downward drift of the non-settling populations, so settling dominates their wall-normal motion near the wall. For the non-settling populations, we evaluated the lift force a posteriori from the fluid velocity and vorticity sampled by the particles. In the buffer layer ($5\le z^+<15$), its mean wall-normal component is less than a fifth of the mean wall-normal drag for $St_0\le10$, but ranges from a fifth to several times the drag for $St_0=50$--$200$. The near-wall concentrations of these three sizes should therefore be read as those of particles subject to drag only. Lift was simulated only at the strongest settling, at which no edge peak forms, so its effect on the edge accumulation also remains to be assessed.


\section{Conclusions}\label{sec4}

We studied, using direct numerical simulations, the transport of small inertial particles in neutral and stably stratified temporally developing turbulent boundary layers. Our results show that stratification affects the particles in two distinct ways: near the wall, mainly through the friction velocity, and at the boundary-layer edge, through the slower growth of the layer.

Near the wall, turbophoresis and the sampling of low-speed streaks follow similar dynamics in inner units in the two flows. The lower friction velocity of the stable layer makes the friction Stokes number of each population decrease faster, but it does not account for the whole difference: at matched friction Stokes number, the near-wall concentration remains several times larger in the neutral case, since it also depends on the supply of particles from the outer layer, organized by the outer Stokes number. In the outer layer, the neutral concentration profiles are self-similar at matched outer Stokes number, as in spatially developing layers, whereas the stratified ones require an additional parameter that remains to be identified.

The most remarkable effect of stratification is a concentration peak just beneath the turbulent/non-turbulent interface, which keeps growing, whereas the neutral layer forms only a weak and transient one. This peak does not result from a stronger upward drift of the particles, which is similar in the two flows, but from the slower rise of the stratified interface. In the neutral case, the edge outruns the particles and entrainment returns them into the layer; in the stable case, the more inertial particles nearly keep pace with the interface, which also entrains little fluid from above. The ratio $\Lambda$ of the mean drift to the edge speed captures this difference, and flux continuity across the edge relates it to the height of the peak.

When gravity is included, settling speeds comparable to the upward drift suppress the edge accumulation, and particles at the Froude numbers of aeolian sandstorms  out of the layer, since the simulations include no emission from the ground. The shear-induced lift barely affects the strongly settling populations, but may matter near the wall for the larger particles without settling. Future work will include a finer analysis of the particle histories, to follow individual particles from their release to the edge, two-point statistics such as concentration and velocity correlation functions, to compare the spatial organization of particles in both flows, and the effect of the shear-induced lift on the non-settling particles.

\backmatter

\section*{Acknowledgements}
This work was supported by a Wallonia-Brussels International (WBI) Postdoctoral Excellence Scholarship for the academic years 2023--2024 and 2024--2025. The simulations used the Dutch national supercomputer Snellius through NWO grant no.~2024/ENW/01704792.

\section*{Ethics declarations}

\subsection*{Competing interests}
The authors have no competing interests to declare that are relevant to the content of this article.

\subsection*{Author contributions}
B.~Hardy: Conceptualization, Methodology, Software, Investigation, Validation, Visualization, Funding acquisition, Writing -- original draft. A.~Ramogida: Methodology, Software, Investigation, Writing -- review \& editing. M.~Norouzi: Methodology, Software, Writing -- review \& editing. P.~Costa: Conceptualization, Methodology, Software, Funding acquisition, Resources, Supervision, Writing -- review \& editing.

\subsection*{Data availability}
The data that support the findings of this study are available from the corresponding author upon reasonable request.

\subsection*{Use of AI tools}
Generative AI tools were used to assist with language editing of the manuscript and with writing the post-processing scripts. They were not used to generate the simulation data, and did not replace the authors' reasoning, interpretation or critical judgement. All AI-assisted content was reviewed and verified by the authors, who take full responsibility for the content of this article.

\bibliography{biblio}

\end{document}